\documentclass[journal]{IEEEtran}
\usepackage{cite}
\usepackage{amsmath,amssymb,amsfonts,mathtools}
\usepackage{graphicx}
\usepackage{booktabs}
\usepackage{multirow}
\usepackage{array}
\usepackage{algorithm}
\usepackage{algpseudocode}
\usepackage{xcolor}
\usepackage{bm}
\usepackage{tikz}
\usetikzlibrary{arrows.meta,positioning,fit,backgrounds,calc,angles,quotes,shapes.arrows}
\usepackage{pgfplots}
\usepgfplotslibrary{groupplots}
\usepackage{placeins}
\usepackage{adjustbox}
\usepackage[hidelinks]{hyperref}
\usepackage[capitalize,nameinlink]{cleveref}
\definecolor{cNavy}{HTML}{0F2C3C}
\definecolor{cTeal}{HTML}{1F8A7A}
\definecolor{cSand}{HTML}{D9A066}
\definecolor{cGrey}{HTML}{9AA5AE}
\definecolor{cAmber}{HTML}{B45309}
\definecolor{cSky}{HTML}{5B8DB8}
\definecolor{cSoft}{HTML}{E8F2F0}
\pgfplotsset{compat=1.17,
  every axis/.append style={font=\footnotesize, tick label style={font=\scriptsize}, label style={font=\footnotesize},
    legend style={font=\scriptsize, draw=none, fill=white, fill opacity=0.85, text opacity=1},
    axis line style={black!70}, tick style={black!70}, major grid style={black!12}},
  paperbar/.style={ybar, bar width=4pt, ymajorgrids, enlarge x limits=0.08, area legend}}

\pgfplotsset{panel/.style={scale only axis, width=0.74\linewidth, height=3.3cm,
  tick label style={font=\scriptsize}, label style={font=\footnotesize},
  legend style={font=\scriptsize, draw=none, fill=none, at={(0.5,1.03)}, anchor=south, /tikz/every even column/.append style={column sep=4pt}},
  legend cell align=left}}

\newtheorem{theorem}{Theorem}
\newtheorem{proposition}{Proposition}
\newtheorem{lemma}{Lemma}
\newtheorem{corollary}{Corollary}

\crefname{proposition}{Proposition}{Propositions}
\crefname{lemma}{Lemma}{Lemmas}
\crefname{theorem}{Theorem}{Theorems}
\crefname{corollary}{Corollary}{Corollaries}
\crefname{definition}{Definition}{Definitions}
\crefname{algorithm}{Algorithm}{Algorithms}
\newcommand{\R}{\mathbb{R}}
\newcommand{\E}{\mathbb{E}}

\newcommand{\ind}{\mathbb{I}}
\newcommand{\cP}{\mathcal{P}}
\newcommand{\cK}{\mathcal{K}}
\newcommand{\cG}{\mathcal{G}}
\newcommand{\cS}{\mathcal{S}}
\newcommand{\cE}{\mathcal{E}}
\newcommand{\cV}{\mathcal{V}}
\newcommand{\cF}{\mathcal{F}}
\newcommand{\sparc}{\textsc{Sparc}}
\DeclareMathOperator*{\argmin}{arg\,min}

\DeclareMathOperator*{\lexmax}{lex\,max}

\begin{document}
\title{Priority-Safe Control of Sparse LEO Satellite Networks with Federated Capacity Booking}

\author{Hassan~Khodaiemehr,
Qihao~Zhang,
Weixiao~Wang,
Khadijeh~Bagheri,
Amin~Mohajer,
Maryam~Bavaghar,
and~Chen~Feng%
\thanks{The authors are with the School of Engineering, Faculty of Applied Science, The University of British Columbia (Okanagan Campus), Kelowna, BC, Canada (e-mail: hassan.khodaiemehr@ubc.ca; qihao.zhang@ubc.ca; weixiao.wang@ubc.ca; khadijeh.bagheri@ubc.ca; amin.mohajer@ubc.ca; maryam.bavaghar@ubc.ca; chen.feng@ubc.ca).}}

\markboth{IEEE Transactions on Networking}{Khodaiemehr \MakeLowercase{\textit{et al.}}: Priority-Safe Control of Sparse LEO Satellite Networks}

\maketitle

\begin{abstract}
Sparse low-Earth-orbit (LEO) constellations can serve remote regions, but their inter-satellite topology can disconnect, a few gateways become bottlenecks and capacity must be booked before mission traffic appears. This paper formulates multi-class control as a lexicographic program, decomposes it by timescale and develops \sparc, a framework with verifiable components: a polynomial terminal-limited topology construction with connectivity certificates for an NP-hard design problem; a sequence of linear programs that is provably priority-safe, unlike fixed-weight objectives; a booking-aware subset cut condition under which gateway-diverse candidate sets attain the aggregate feeder bound; and quantile booking rules that minimize the shortage--overage cost of per-minute demand. On a 198-satellite high-latitude case with 30 matched seeds, \sparc{} achieves a mean per-minute delivered fraction of 99.7\% at three times the planned traffic in the hardest scenario, against 2.7\% for TinyLEO, 31.3\% for weighted-priority and 62.3\% for max-min fair traffic engineering. On identical candidate paths, priority ordering raises command traffic from 63.0\% to 99.99\% at unchanged total, whereas gateway diversity raises the total. Real-packet emulation confirms reachability and exposes a trade-off between fewer route changes and longer receipt gaps. Notice-aware federated booking delivers 1.8--3.2 points more than a recent-traffic rule at equal unused allocation.
\end{abstract}


\section{Introduction}
\IEEEPARstart{L}{ow-Earth-orbit} (LEO) constellations with laser inter-satellite links (ISLs) can serve regions that terrestrial and geostationary systems reach poorly, including polar and sub-polar areas, oceans and remote communities~\cite{delportillo2019,handley2018delay}. Networking research has concentrated on mega-constellations with thousands of satellites, dense coverage and many gateways~\cite{handley2018delay,bhattacherjee2019topology,hypatia2020}. Many operators, however, will deploy \emph{sparse} constellations with a few hundred satellites, a handful of gateways and a mission-oriented traffic mix in which a small volume of command-and-control (C2) traffic must never wait behind bulk data. Such systems behave differently from dense ones. TinyLEO~\cite{tinyleo2025} has shown that a small constellation can serve global demand when the ISL topology follows the traffic; where demand is thin, however, a traffic-driven plan leaves many satellites without links. In the high-latitude case study of this paper it splits a 198-satellite constellation into about 95 components and leaves two of four remote sites without any route.

\begin{figure*}[!t]
\centering
\resizebox{\textwidth}{!}{\begin{tikzpicture}[font=\footnotesize, >={Stealth[length=2.2mm]},
  blk/.style={draw=#1, line width=0.8pt, fill=white, rounded corners=2pt, minimum height=1.0cm, text width=2.85cm, align=center, inner sep=2pt, execute at begin node={\hyphenpenalty=10000\exhyphenpenalty=10000}},
  ts/.style={font=\scriptsize\itshape, text=cAmber, anchor=west, align=left},
  lanelab/.style={font=\scriptsize\bfseries, text=white, rotate=90, anchor=center},
  big/.style={single arrow, draw=none, fill=#1, minimum height=0.75cm, single arrow head extend=3pt, minimum width=0.55cm}]
\usetikzlibrary{shapes.arrows}
\def\xa{1.45}\def\xb{5.55}\def\xc{9.65}\def\xd{13.75}
\fill[cTeal!8, rounded corners=4pt] (-0.35,2.55) rectangle (15.55,4.25);
\fill[cNavy!7, rounded corners=4pt] (-0.35,0.45) rectangle (15.55,2.15);
\fill[cAmber!8, rounded corners=4pt] (-0.35,-1.65) rectangle (15.55,0.05);
\fill[cTeal, rounded corners=2pt] (-1.05,2.55) rectangle (-0.5,4.25); \node[lanelab] at (-0.775,3.4) {Knowledge};
\fill[cNavy, rounded corners=2pt] (-1.05,0.45) rectangle (-0.5,2.15); \node[lanelab] at (-0.775,1.3) {Control};
\fill[cAmber, rounded corners=2pt] (-1.05,-1.65) rectangle (-0.5,0.05); \node[lanelab] at (-0.775,-0.8) {Data};
\node[ts] at (15.7,3.4) {every 5 min,\\10 min ahead};
\node[ts] at (15.7,1.3) {ISLs, split: 1 min\\paths: 5 min};
\node[ts] at (15.7,-0.8) {sub-second};
\node[blk=cTeal] (meas) at (\xa,3.3) {\textbf{Telemetry}\\{\scriptsize per site and class; ISL age; gaps}};
\node[blk=cTeal] (stg) at (\xb,3.3) {\textbf{Link-removal warning}\\{\scriptsize ST-GNN $\rightarrow r_e$}};
\node[blk=cTeal] (flb) at (\xc,3.3) {\textbf{FL-Book booking}\\{\scriptsize quantile levels $\hat B^{(\tau)}_{ic}$}};
\node[blk=cTeal] (agg) at (\xd,3.3) {\textbf{FedPer server}\\{\scriptsize shared layers $\bm\theta$ only}};
\node[blk=cNavy] (tl4) at (\xa,1.2) {\textbf{ISL plan} ($\mathcal{P}_1$)\\{\scriptsize degree $\le T$, connected}};
\node[blk=cNavy] (acc) at (\xb,1.2) {\textbf{Access and gateways}\\{\scriptsize $s\in\mathcal{V}_u(t)$, $g\in\mathcal{G}_{\rm live}$}};
\node[blk=cNavy] (pth) at (\xc,1.2) {\textbf{Candidate paths} ($\mathcal{P}_2$)\\{\scriptsize delay-feasible, gateway-diverse}};
\node[blk=cNavy] (lex) at (\xd,1.2) {\textbf{Lexicographic split} ($\mathcal{P}_3$)\\{\scriptsize LPs (A), (B), freeze}};
\node[blk=cAmber] (ms) at (\xa,-0.9) {\textbf{Measurement}\\{\scriptsize rate, delay, loss, gaps}};
\node[blk=cAmber] (stgc) at (\xb,-0.9) {\textbf{Staged access change}\\{\scriptsize make-before-break}};
\node[blk=cAmber] (gw) at (\xc,-0.9) {\textbf{Gateway anycast}\\{\scriptsize terrestrial backhaul}};
\node[blk=cAmber] (srv) at (\xd,-0.9) {\textbf{SRv6 segment lists}\\{\scriptsize per-path rate ceilings}};
\draw[-{Stealth[length=2.6mm]},very thick,cTeal] (meas)--(stg); \draw[-{Stealth[length=2.6mm]},very thick,cTeal] (stg)--(flb); \draw[{Stealth[length=2.6mm]}-{Stealth[length=2.6mm]},very thick,cTeal] (flb)--(agg);
\draw[-{Stealth[length=2.6mm]},very thick,cNavy] (tl4)--(acc); \draw[-{Stealth[length=2.6mm]},very thick,cNavy] (acc)--(pth); \draw[-{Stealth[length=2.6mm]},very thick,cNavy] (pth)--(lex);
\draw[{Stealth[length=2.6mm]}-,very thick,cAmber!80!black] (ms)--(stgc); \draw[{Stealth[length=2.6mm]}-,very thick,cAmber!80!black] (stgc)--(gw); \draw[{Stealth[length=2.6mm]}-,very thick,cAmber!80!black] (gw)--(srv);
\draw[->,thick,black!55] ($(stg.south)+(0.9,0)$) -- node[pos=0.45,right,font=\scriptsize]{$r_e$} ($(pth.north)+(-0.9,0)$);
\draw[->,thick,black!55] ($(flb.south)+(0.9,0)$) -- node[pos=0.45,right,font=\scriptsize]{$B_k$} ($(lex.north)+(-0.9,0)$);
\node[big=cNavy!60, rotate=-90] at (\xd,0.25) {};
\node[font=\scriptsize, text=cNavy, anchor=west] at (\xd+0.35,0.25) {install paths, rates};
\node[big=cTeal!60, rotate=90] at (\xa,2.35) {};
\node[big=cTeal!60, rotate=90] at (\xa,0.25) {};
\node[font=\scriptsize, text=cTeal!70!black, anchor=west] at (\xa+0.35,0.25) {telemetry every minute};
\end{tikzpicture}}
\caption{\sparc{} architecture. The knowledge plane produces orbit-predicted link-persistence risks $r_e$ and federated booking levels $B_k$; the control plane solves the topology, access, path-selection and rate-allocation subproblems on their own timescales; the data plane enforces the decisions and returns telemetry every minute.}
\label{fig:arch}
\end{figure*}
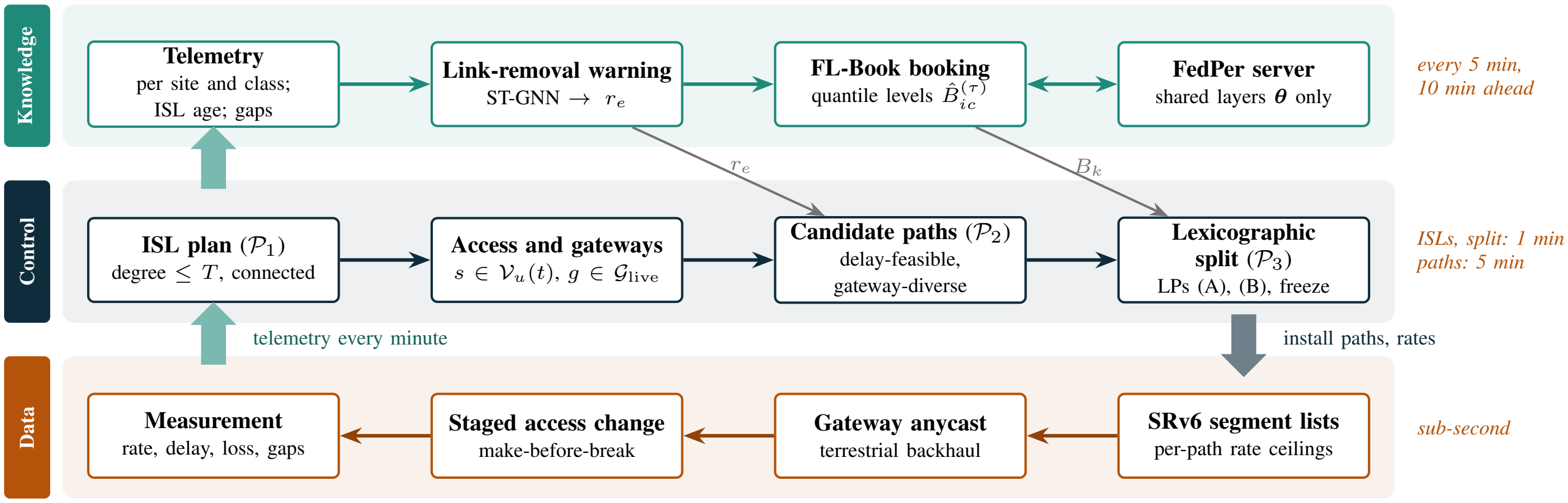

Four coupled difficulties arise under gateway loss, satellite loss, surges, ISL failures and weather: the ISL plan must stay connected under a hard optical-terminal budget; the gateway nearest the remote region is both the cheapest exit and the smallest, and becomes a bottleneck; a lower class must never take capacity from a higher one, even on long paths; and the serving satellite changes every few minutes while capacity must be booked before mission traffic appears.

\emph{Contributions.} This paper develops \sparc{} (Sparse-constellation Priority-safe Adaptive Routing and Capacity booking), a closed-loop control framework, and analyzes each of its components (\cref{tab:contrib}). The building blocks are classical; the contribution lies in their combination, their conditions of validity and the separation of their effects, evaluated against TinyLEO~\cite{tinyleo2025}, weighted-priority and max-min fair traffic engineering with 30 matched seeds per configuration, in a flow simulator and in a real-packet emulation of all 198 satellites with IPv6 segment routing~\cite{rfc8986}.

\begin{table}[!t]
\centering
\caption{Contributions of This Paper}
\label{tab:contrib}
\scriptsize
\setlength{\tabcolsep}{3pt}
\renewcommand{\arraystretch}{1.12}
\begin{tabular}{@{}>{\raggedright}p{0.17\columnwidth}>{\raggedright}p{0.58\columnwidth}>{\raggedright\arraybackslash}p{0.19\columnwidth}@{}}
\toprule
Component & Result & Where\\
\midrule
Formulation & Lexicographic multi-class control with terminal, visibility, capacity and delay constraints; timescale decomposition into four subproblems & Sec.~\ref{sec:model}\\
Topology & NP-hardness on general candidate graphs; polynomial plan within the terminal budget, certified connected or two-edge-connected & Props.~\ref{prop:hard},~\ref{prop:tl4}\\
Rate allocation & Feasible, optimal and priority-safe sequential LPs; fixed weights admit inversions; safe weights are instance-dependent & Thms.~\ref{thm:lex},~\ref{thm:weights}; Prop.~\ref{prop:inversion}\\
Gateways & Subset cut condition for feeder-limited service; gateway-diverse candidates attain the aggregate feeder bound & Prop.~\ref{prop:cut}; Thm.~\ref{thm:feeder}\\
Mobility & Stage-wise churn bound; make-before-break access change with a receipt-gap bound from pass durations & Lems.~\ref{lem:vis}, \ref{lem:churn}; Prop.~\ref{prop:gap}\\
Booking & Quantile rules minimize shortage--overage cost (atoms allowed) and are frontier-optimal; frontier monotone in information; notice saturation; federated quantile forecaster FL-Book & Thm.~\ref{thm:frontier}; Cor.~\ref{cor:notice}; Sec.~\ref{sec:flbook}\\
Evaluation & Controlled ablations on fixed candidate paths; flow simulator and real-packet emulator; open code, inputs and results~\cite{leohsn_code} & Sec.~\ref{sec:eval}\\
\bottomrule
\end{tabular}
\end{table}

\emph{Related work.} Handley showed that ISL meshes can beat terrestrial fibre in latency~\cite{handley2018delay}; Bhattacherjee and Singla studied terminal-limited ISL topology design~\cite{bhattacherjee2019topology}; Hypatia simulates mega-constellations at packet level~\cite{hypatia2020}; and TinyLEO~\cite{tinyleo2025} plans ISLs with an orbital model-predictive controller driven by geographic demand and provides the control abstraction and data plane on which this work builds. These works target dense networks or global demand; the thin regional case here is a different demand distribution, not a replication of TinyLEO's global comparison. Giambene \emph{et al.} studied gateway diversity under feeder outages~\cite{giambene2015gateway} and Li \emph{et al.} multipath scheduling in ultra-dense LEO networks~\cite{li2025multipath}; here several live gateways carry shares of a demand under strict class priority. WAN traffic engineering allocates rates over tunnels with priorities and max-min fairness~\cite{b4,swan,danna2012maxmin}, and preemptive programs coincide with weighted ones only for instance-dependent weights~\cite{sherali1983}. Delay-budgeted path selection is a resource-constrained shortest-path problem~\cite{handler1980rcsp,ahuja1993}. Graph models forecast traffic~\cite{yu2018stgcn}; federated and personalized learning train shared models without moving data~\cite{fedavg2017,fedprox2020,fedper2019}; quantile regression~\cite{koenker1978quantile} and conformal calibration~\cite{vovk2005,romano2019cqr} yield risk-controlled forecasts. Case data, code and results are available in the project repository~\cite{leohsn_code}.

\section{System Model and Problem Formulation}
\label{sec:model}

\subsection{Geometry, Network and Traffic}
Time is slotted into snapshots $t\in\{1,2,\dots\}$ of one minute. The constellation $\cS$ is organized in orbital planes $\Pi=\{\pi_1,\dots,\pi_M\}$, each containing at least three satellites, and each satellite carries $T\ge2$ optical terminals. Let $\bm r_i(t)\in\R^3$ denote the Earth-centred position of satellite $i$. A pair $(i,j)$ is an ISL candidate at $t$ if $\|\bm r_i-\bm r_j\|\le\rho_{\max}$, if pointing limits permit it (at high latitude only same-plane pairs), and if the line of sight clears the Earth by a margin $\delta$:
\begin{equation}
\min_{\alpha\in[0,1]}\big\|(1-\alpha)\bm r_i+\alpha\bm r_j\big\|\ \ge\ R_\oplus+\delta .
\label{eq:los}
\end{equation}
The left-hand side is the distance from the Earth's centre to the segment; it is attained at $\alpha^\star=\mathrm{clip}_{[0,1]}\big(\bm r_i^\top(\bm r_i-\bm r_j)/\|\bm r_i-\bm r_j\|^2\big)$, the minimizer of the convex quadratic $\|\bm r_i+\alpha(\bm r_j-\bm r_i)\|^2$ over $[0,1]$. The candidate set is $\mathcal{C}(t)$; adjacent satellites of a plane are assumed to be candidates, which holds whenever the in-plane spacing satisfies the range and clearance conditions. The ISL delay is $\tau_{ij}=\|\bm r_i-\bm r_j\|/c$. Station $u$ sees satellite $s$ if the elevation $\varepsilon_{us}(t)\ge\varepsilon_{\min}$, and $\cV_u(t)$ denotes the visible set.

\begin{figure}[!htb]
\centering
\begin{tikzpicture}[font=\footnotesize,>=Stealth,scale=0.95]
\def\Re{2.0}\def\Rs{2.7}
\begin{scope}
\clip (-1.6,-0.4) rectangle (3.6,3.05);
\fill[cSky!12] (0,0) circle (\Re);
\draw[black!60] (0,0) circle (\Re);
\draw[black!30,dashed] (0,0) circle (\Rs);
\end{scope}
\coordinate (O) at (0,0); \coordinate (U) at (90:\Re); \coordinate (S) at (50:\Rs);
\coordinate (Hz) at ($(U)+(2.6,0)$);
\draw[black!45] ($(U)+(-1.2,0)$)--(Hz) node[right,font=\scriptsize]{local horizon};
\draw[black!55] (O)--(U); \draw[black!55] (O)--(S);
\draw[cTeal,thick] (U)--(S);
\fill (O) circle (1.1pt) node[below=1pt]{$O$};
\fill[cAmber] (U) circle (1.7pt) node[above left=-1pt]{$u$};
\fill[cNavy] (S) circle (1.9pt) node[above right=-1pt]{$s$};
\pic[draw,angle radius=7mm,"$\varepsilon$",angle eccentricity=1.35] {angle=Hz--U--S};
\pic[draw,angle radius=8mm,"$\lambda$",angle eccentricity=1.3] {angle=S--O--U};
\node[font=\scriptsize,anchor=east] at ($(O)!0.55!(U)+(-0.05,0)$) {$R_\oplus$};
\node[font=\scriptsize,anchor=north west] at ($(O)!0.62!(S)+(0.05,0)$) {$R_\oplus{+}h$};
\node[font=\scriptsize,text=cTeal,anchor=south] at ($(U)!0.62!(S)+(0,0.04)$) {$\rho$};
\end{tikzpicture}
\caption{Visibility geometry: elevation $\varepsilon$ at station $u$, Earth central angle $\lambda$ and slant range $\rho$ to satellite $s$ at altitude $h$.}
\label{fig:geom}
\end{figure}
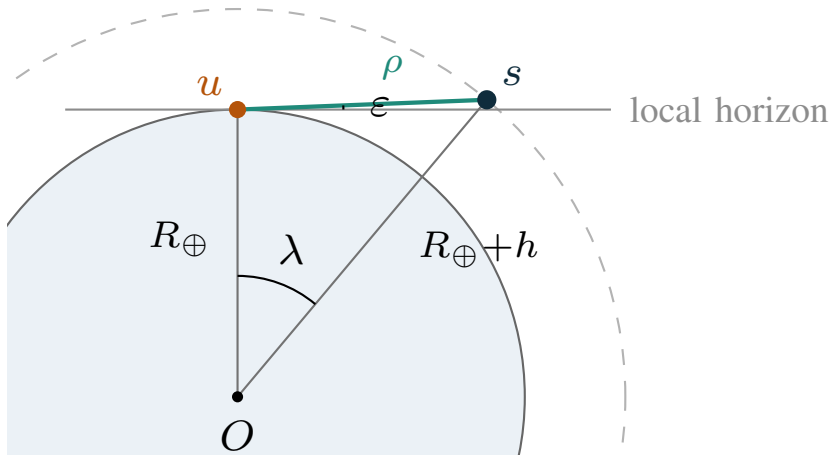

\begin{lemma}[Coverage angle and pass duration]
\label{lem:vis}
For a circular orbit of altitude $h$ and elevation mask $\varepsilon\in[0,\pi/2)$, the largest Earth central angle between a station and a visible satellite is
\begin{equation}
\lambda_{\max}(h,\varepsilon)=\arccos\!\Big(\frac{R_\oplus\cos\varepsilon}{R_\oplus+h}\Big)-\varepsilon ,
\label{eq:lambda}
\end{equation}
the largest slant range is $\rho^{\rm g}_{\max}=\sqrt{(R_\oplus+h)^2-R_\oplus^2\cos^2\varepsilon}-R_\oplus\sin\varepsilon$, and, for a non-rotating Earth, a single pass lasts at most $D_{\rm pass}=\lambda_{\max}P_{\rm orb}/\pi$, where $P_{\rm orb}=2\pi\sqrt{(R_\oplus+h)^3/\mu_\oplus}$ is the orbital period.
\end{lemma}
\begin{IEEEproof}
Consider the triangle formed by the Earth's centre $O$, the station $u$ and the satellite $s$ at elevation exactly $\varepsilon$ (\cref{fig:geom}). The side $Ou$ has length $R_\oplus$, the side $Os$ has length $R_\oplus+h$, and the interior angle at $u$ equals $\pi/2+\varepsilon$, because $\overline{uO}$ is perpendicular to the local horizon and $\overline{us}$ lies $\varepsilon$ above it. By the law of sines, $\sin\angle usO/R_\oplus=\sin(\pi/2+\varepsilon)/(R_\oplus+h)$, which gives $\sin\angle usO=R_\oplus\cos\varepsilon/(R_\oplus+h)$. The angle $\angle usO$ is acute because it is opposite the shorter side $Ou$, hence $\angle usO=\arcsin(R_\oplus\cos\varepsilon/(R_\oplus+h))$. Since the angles of the triangle sum to $\pi$, the central angle is $\lambda=\pi-(\pi/2+\varepsilon)-\angle usO=\pi/2-\varepsilon-\arcsin(\cdot)=\arccos(R_\oplus\cos\varepsilon/(R_\oplus+h))-\varepsilon$. Elevation decreases as the central angle grows, so a satellite is visible if and only if its central angle is at most $\lambda_{\max}$. The law of cosines in the same triangle gives $(R_\oplus+h)^2=R_\oplus^2+\rho^2+2R_\oplus\rho\sin\varepsilon$, whose positive root is the stated slant range. Finally, a satellite on a circular orbit moves along a great circle at angular rate $2\pi/P_{\rm orb}$ with $P_{\rm orb}$ given by Kepler's third law~\cite{vallado2013}. The set of points of that great circle within central angle $\lambda_{\max}$ of $u$ is an arc of length at most $2\lambda_{\max}$, with equality when the great circle passes through the zenith of $u$; dividing by the angular rate yields $D_{\rm pass}$.
\end{IEEEproof}

The ground segment comprises remote sites $\mathcal{A}$, destinations $\mathcal{H}$ and gateways $\cG$ with feeder capacities $C_g$. At snapshot $t$ the network is a directed graph $\mathcal{N}(t)=(\cV,\cE(t))$ whose edges are ISLs $\cE^{\rm I}(t)\subseteq\mathcal{C}(t)$, access links to visible satellites, gateway feeders and terrestrial backhaul; edge $e$ has capacity $C_e$, shared by both directions of an ISL, and delay $\tau_e$, and traffic landing at gateway $g$ reaches destination $h$ with backhaul delay $\tau^{\rm T}_{gh}$. Demands $k\in\cK$ belong to classes $q\in\{Q,\dots,1\}$ with strict priority, $Q$ being the C2 class; demand $k$ has source $o_k$, destination $h_k$, class $q_k$, one-way delay budget $D_k$ and offered rate $a_k(t)$, and $\cK_q$ is the set of class-$q$ demands.

\subsection{Problem Formulation and Decomposition}
Let $B_k$ be the capacity booked for $k$ in advance ($B_k=\infty$ when booking is not used) and $d_k=\min\{a_k,B_k\}$ the admissible rate. For a class vector $\bm y_q=(y_k)_{k\in\cK_q}$, let $\bm\vartheta(\bm y_q)$ be the vector of ratios $y_k/d_k$, $k\in\cK_q$, $d_k>0$, sorted in non-decreasing order; the normalizers are fixed inputs, and unreachable demands stay in the vector with $y_k=0$. The control objective at each snapshot is
\begin{equation}
\begin{aligned}
\mathcal{P}_0:\ \lexmax_{\cE^{\rm I},\,\sigma,\,\{\cP_k\},\,\bm x}\ & \big(\bm\vartheta(\bm y_Q),\,\bm\vartheta(\bm y_{Q-1}),\,\dots,\,\bm\vartheta(\bm y_1)\big)\\
\text{s.t.}\ \ & \deg_{\cE^{\rm I}}(i)\le T,\ \ \cE^{\rm I}\subseteq\mathcal{C}(t),\ \ \sigma(u)\in\cV_u(t),\\
& \cP_k\subseteq\Omega_k(\cE^{\rm I},\sigma),\ \tau(p)\le D_k\ \ \forall k,p\in\cP_k,\\
& \textstyle\sum_{k}\sum_{p\ni e}x_{kp}\le C_e\quad\forall e,\quad x_{kp}\ge0,\\
& y_k=\textstyle\sum_p x_{kp}\le d_k\ \ \forall k,
\end{aligned}
\label{eq:P0}
\end{equation}
where $\sigma$ is the access assignment, $\Omega_k(\cE^{\rm I},\sigma)$ the set of paths from $o_k$ to $h_k$ in the graph induced by the selected ISLs and access links, and $\tau(p)$ the modeled delay of path $p$ including backhaul; the class vectors are compared in the leximin order. Secondary objectives are few avoidable route changes, short access-change interruptions and little unused booked capacity. Problem $\mathcal{P}_0$ couples a combinatorial topology choice, delay-constrained path selection, multi-class rate allocation and forecasting under uncertainty, and it must be re-solved every minute. \sparc{} decomposes it by timescale (\cref{fig:arch}): a topology for $\mathcal{P}_1$ is constructed every minute (\cref{sec:topology}); delay-feasible, gateway-diverse candidate sets ($\mathcal{P}_2$) every five minutes; the rate allocation for fixed paths ($\mathcal{P}_3$) every minute (\cref{thm:lex}); and the bookings ($\mathcal{P}_4$) every five minutes, $L_{\rm dec}$ minutes ahead (\cref{sec:flbook}). Within each class, $\mathcal{P}_3$ maximizes the first leximin component (the smallest share normalized by the attainable rate of \cref{sec:lex}) and then net throughput, a tractable relaxation of the full leximin order; the decomposition across stages is heuristic and does not reproduce the feasible set of \eqref{eq:P0}, which omits the connectivity cuts of $\mathcal{P}_1$ and the headroom of $\mathcal{P}_3$. \cref{sec:eval} compares the result with a relaxed reference.

\section{Connectivity-First Topology}
\label{sec:topology}

Let $z_{ij}\in\{0,1\}$ indicate that candidate $(i,j)$ is selected. The topology subproblem is
\begin{equation}
\begin{aligned}
\mathcal{P}_1:\ \min_{\bm z}\ & \textstyle\sum_{(i,j)\in\mathcal{C}(t)}c_t(i,j)\,z_{ij}\\
\text{s.t. } & \textstyle\sum_{j}z_{ij}\le T\quad\forall i\in\cS,\\
& \textstyle\sum_{(i,j)\in\delta(U)}z_{ij}\ge\kappa_{\rm s}\quad\forall\,\emptyset\neq U\subsetneq\cS,
\end{aligned}
\label{eq:P1}
\end{equation}
where $\delta(U)$ is the set of candidates with exactly one endpoint in $U$, $\kappa_{\rm s}=2$ requests survivability of any single link failure and is relaxed to $1$ when infeasible, and the link cost
\begin{equation}
\begin{split}
c_t(i,j)=\frac{\|\bm r_i-\bm r_j\|}{1000\,{\rm km}}&-b_{\rm keep}\ind\{(i,j)\in\cE^{\rm I}(t-1)\}\\
&-b_{\rm dem}\ind\{\Lambda_{ij}(t)>0\}
\end{split}
\label{eq:tl4cost}
\end{equation}
favours short links, links that already exist (optical re-acquisition takes seconds to minutes) and links between geographic cells with demand $\Lambda_{ij}(t)>0$.

\begin{proposition}[Hardness]
\label{prop:hard}
For general candidate graphs $\mathcal{C}$, deciding whether $\mathcal{P}_1$ is feasible is NP-complete for $T=2$ and $\kappa_{\rm s}=1$; consequently $\mathcal{P}_1$ is NP-hard.
\end{proposition}
\begin{IEEEproof}
Membership in NP is immediate: a selection $\bm z$ can be checked for the degree bound and for connectivity in polynomial time. For hardness, reduce from the Hamiltonian path problem, which is NP-complete~\cite{garey1979}. Given a graph $G=(V,E)$, let the satellites be $V$, let $\mathcal{C}=E$, set $T=2$, $\kappa_{\rm s}=1$ and all costs to zero. A feasible $\bm z$ selects a connected spanning subgraph of $G$ with maximum degree two. A connected graph with maximum degree two is either a path or a cycle; since it spans $V$, it is a Hamiltonian path or a Hamiltonian cycle, and deleting one edge of a Hamiltonian cycle leaves a Hamiltonian path. Conversely, a Hamiltonian path of $G$ is a feasible selection. Hence $\mathcal{P}_1$ is feasible if and only if $G$ has a Hamiltonian path, and the reduction is polynomial. An algorithm that solves $\mathcal{P}_1$ decides feasibility, which proves NP-hardness.
\end{IEEEproof}
The reduction uses arbitrary candidate graphs; it does not establish hardness for the restricted family generated by a specific orbital geometry, and it motivates a polynomial construction with verifiable output rather than an exact solver.

\sparc{} constructs a topology for $\mathcal{P}_1$ with the polynomial heuristic of \cref{alg:tl4}, which exploits the plane structure of the constellation. Two terminals of every satellite connect its in-plane neighbours and form one ring per plane; in-plane links have constant length and are never re-pointed. The remaining $T-2$ terminals connect the rings through two Kruskal passes over the planes~\cite{ahuja1993}, and leftover terminals are matched greedily. Let $H_t$ denote the multigraph on $\Pi$ that contains one edge for every cross-plane candidate.

\begin{algorithm}[!htb]
\caption{Terminal-limited ISL plan at snapshot $t$}
\label{alg:tl4}
\begin{algorithmic}[1]
\Require candidates $\mathcal{C}(t)$, costs $c_t$, previous plan $\cE^{\rm I}(t-1)$
\State $E\gets$ in-plane rings; $f_i\gets T-2$ free terminals for all $i$
\State sort cross-plane candidates by $c_t$; union--find $\mathcal{U}\gets\Pi$
\For{$(i,j)$ in sorted order} \Comment{forest $A$}
  \If{$\mathcal{U}(i)\neq\mathcal{U}(j)$ \textbf{and} $f_i,f_j\ge1$}
    \State $E\gets E\cup\{(i,j)\}$; $f_i\gets f_i-1$; $f_j\gets f_j-1$; merge
  \EndIf
\EndFor
\State reset $\mathcal{U}\gets\Pi$; repeat lines 3--7 on $\mathcal{C}(t)\setminus E$ \Comment{forest $B$}
\State match remaining free terminals greedily by $c_t$ \Comment{fill}
\State \Return $\cE^{\rm I}(t)\gets E$
\end{algorithmic}
\end{algorithm}

\begin{proposition}[Guarantees of \cref{alg:tl4}]
\label{prop:tl4}
\begin{enumerate}
\item[(a)] Every satellite uses at most $T$ terminals.
\item[(b)] If forest $A$ spans $H_t$, that is, pass $A$ ends with a single union--find class, then $\cE^{\rm I}(t)$ is connected.
\item[(c)] If forests $A$ and $B$ both span $H_t$, then $\cE^{\rm I}(t)$ is two-edge-connected.
\item[(d)] The running time is $O(|\mathcal{C}(t)|\log|\mathcal{C}(t)|)$.
\end{enumerate}
\end{proposition}
\begin{IEEEproof}
(a) After line 1 every satellite uses two terminals and $f_i=T-2\ge0$. Lines 4--5 and the fill step add an edge only if both endpoints have $f\ge1$, and decrement $f$ at both endpoints; therefore $f_i\ge0$ holds throughout and satellite $i$ uses $T-f_i\le T$ terminals.

(b) Each ring is a cycle through all satellites of its plane and is therefore connected. Contract every plane to a single vertex. The edges of forest $A$ then form a forest on $\Pi$, and a single union--find class at the end of the pass means that this forest is a spanning tree of $\Pi$. For two satellites $u\in\pi_a$ and $v\in\pi_b$, take the tree path $\pi_a=\pi_{c_0},\pi_{c_1},\dots,\pi_{c_m}=\pi_b$; consecutive planes are joined by an edge of $A$ whose endpoints lie in the respective rings, and within each ring any two satellites are joined. Concatenation yields a $u$--$v$ walk in $\cE^{\rm I}(t)$.

(c) Remove an arbitrary edge $e$ from $\cE^{\rm I}(t)$. If $e$ is a ring edge, its ring, a cycle with at least three vertices, becomes a Hamiltonian path of the plane and remains connected; all other rings and both forests are intact, and (b) applied to forest $A$ shows that the graph remains connected. If $e$ belongs to forest $A$, then $e\notin B$ because pass $B$ operates on $\mathcal{C}(t)\setminus E$; all rings are intact and forest $B$ spans $H_t$, and (b) applied to $B$ establishes connectivity. The case $e\in B$ is symmetric, and edges added by the fill step are not needed for connectivity. Hence no single edge removal disconnects the graph.

(d) Sorting the cross-plane candidates costs $O(|\mathcal{C}(t)|\log|\mathcal{C}(t)|)$. Each of the two passes scans the sorted list once with union--find operations of amortized cost $O(\alpha(M))$, where $\alpha$ is the inverse Ackermann function, and the fill step scans the list once; building the rings costs $O(|\cS|)$. The sorting term dominates.
\end{IEEEproof}

\Cref{prop:tl4}(b)--(c) are \emph{output certificates}: with one free terminal per satellite, if the cheaper of two $\pi_A$--$\pi_B$ candidates uses the only $\pi_B$ endpoint toward $\pi_C$, the greedy pass blocks $\pi_C$ although the other candidate spans all three planes. The output need not minimize the cost in \eqref{eq:P1}, and a failed pass does not prove infeasibility. After failures the rings are rebuilt from surviving satellites and the certificate is checked on the live graph; optical acquisition transients are not modeled.

Beyond the ISL plan, \sparc{} lets station $u$ attach to any $s\in\cV_u(t)$, rather than only to a satellite inside its own geographic cell as in TinyLEO~\cite{tinyleo2025}, and lets traffic for destination $h$ exit at any live gateway and continue over terrestrial fibre (gateway anycast). In the case study of \cref{sec:eval}, the cell-based rule leaves the northernmost site attachable in 29\% of minutes, whereas visibility-based access with the plan of \cref{alg:tl4} attaches every site in every minute.

\section{Priority-Safe, Gateway-Diverse Traffic Engineering}
\label{sec:routing}

\subsection{Candidate Paths and Gateway Diversity}
The edge cost of demand $k$ is
\begin{equation}
w_k(e)=a_{q}\frac{\tau_e}{\tau_{\rm ref}}+g_{q}\,r_e+d_{q}\,\phi\!\Big(\frac{L_e+b_k}{C_e}\Big),
\label{eq:weight}
\end{equation}
where $r_e$ is the fraction of the next ten failure-free orbital snapshots in which edge $e$ is absent (an orbit-predicted persistence risk, not a learned outage probability; unscheduled failures are not known in advance), $L_e$ the current load, $b_k$ the rate of demand $k$, and $\phi(\mu)=\mu/(1-\mu)$ for $\mu\le0.9$, continued linearly with matching slope above $0.9$, a convex congestion penalty. With $\bar q=(q-1)/(Q-1)$, the coefficients are $a_q=1+1.5\bar q$, $g_q=0.25+1.75\bar q$ and $d_q=0.5+2\bar q$, which weight delay, risk and congestion more heavily for higher classes. For each live gateway $g$ the cheapest delay-feasible path exiting at $g$ solves
\begin{equation}
p^\star_{k,g}\in\argmin_{p\in\Omega_{k,g}}\ \textstyle\sum_{e\in p}w_k(e)\quad\text{s.t.}\quad\textstyle\sum_{e\in p}\tau_e+\tau^{\rm T}_{g h_k}\le D_k,
\label{eq:rcsp}
\end{equation}
where $\Omega_{k,g}$ is the set of simple paths from $o_k$ to gateway $g$.

\begin{lemma}[Path selection]
\label{lem:rcsp}
Let every edge delay be rounded up to a positive integer multiple of $\Delta$, and let $N_\Delta=\lceil D_k/\Delta\rceil$. Dynamic programming over (node, quantized delay) states solves \eqref{eq:rcsp} for the rounded delays exactly, or certifies infeasibility, in $O(|\cE|N_\Delta)$ time, and every returned path satisfies the true delay budget.
\end{lemma}
\begin{IEEEproof}
Let $\bar\tau_e=\Delta\lceil\tau_e/\Delta\rceil\ge\Delta$ and let $c(v,d)$ be the minimum cost of a walk from $o_k$ to $v$ whose rounded delay equals $d\Delta$, with $c(o_k,0)=0$ and $c(v,0)=\infty$ for $v\neq o_k$. Every walk of rounded delay $d\Delta>0$ ending at $v$ ends with an edge $(u,v)$ whose prefix has rounded delay $d\Delta-\bar\tau_{uv}<d\Delta$; hence $c(v,d)=\min_{(u,v)\in\cE}\{c(u,d-\bar\tau_{uv}/\Delta)+w_k(u,v)\}$, a recursion that refers only to strictly smaller delays and can be evaluated in increasing $d$. Removing cycles from an optimal walk increases neither cost nor delay, since all costs are non-negative. The optimum of \eqref{eq:rcsp} for rounded delays is $\min\{c(g,d):d\Delta+\tau^{\rm T}_{gh_k}\le D_k\}$, recovered with predecessor pointers; if every such value is infinite, no feasible path exists. Each of the $N_\Delta$ delay levels relaxes every edge once, which gives $O(|\cE|N_\Delta)$ operations. Finally, $\bar\tau_e\ge\tau_e$ for every edge; hence a path that meets the budget with rounded delays meets it with true delays.
\end{IEEEproof}

\Cref{lem:rcsp} is exact for the rounded delays, and rounding up can exclude a path that meets the true budget by less than $|p|\Delta$. The implementation uses a Pareto-label search over (cost, delay) labels capped at 64 labels per node, which is faster but does not certify that a pruned path does not exist.

From a remote region the cheapest exit is usually the nearest gateway $g_{\rm N}$, and low-cost alternates then tend to exit there as well. \sparc{} therefore uses the gateway-diverse candidate set
\begin{equation}
\cP_k(t)=\cP^{\rm alt}_k(t)\cup\{p^\star_{k,g}(t):g\in\cG_{\rm live}(t)\},
\label{eq:gd}
\end{equation}
where $\cP^{\rm alt}_k$ contains up to three diverse low-cost paths to any live gateway (edge-disjoint first, overlap-penalized otherwise). Candidate lists are refreshed every five snapshots and repaired locally when a candidate becomes unusable; \eqref{eq:gd} retains only the per-gateway searches that return a usable path, and does not guarantee one for every pair. Retained candidates are re-checked against the current (modeled) delay budget. Let $U(\cP)=\max\{\sum_k y_k:\ x_{kp}\ge0,\ \sum_k\sum_{p\ni e}x_{kp}\le C_e\ \forall e,\ y_k\le d_k\ \forall k\}$ denote the largest total delivery over candidate sets $\cP=\{\cP_k\}$, without headroom and without class ordering.

\begin{proposition}[Subset cut condition]
\label{prop:cut}
Let $G(k)$ be the set of live gateways reachable by some path in $\cP_k$, and let every path cross exactly one feeder. (a) Every feasible split satisfies, for every subset $S\subseteq\cK$,
\begin{equation}
\textstyle\sum_{k\in S}y_k\ \le\ \sum_{g\in G(S)}C_g,\qquad G(S)=\bigcup_{k\in S}G(k).
\label{eq:cut}
\end{equation}
(b) If, in addition, every non-feeder edge can carry any such split up to $\sum_kd_k$ (an uncongested core), a target vector $0\le y_k\le d_k$ is achievable if and only if \eqref{eq:cut} holds for every $S$, and $U(\cP)=\min_{S\subseteq\cK}\{\sum_{k\notin S}d_k+\sum_{g\in G(S)}C_g\}$.
\end{proposition}
\begin{IEEEproof}
(a) Every unit delivered to a demand in $S$ leaves through the feeder of some $g\in G(S)$, and the total load of these feeders is at most $\sum_{g\in G(S)}C_g$.
(b) Necessity follows from (a). For sufficiency, build the network $\mathcal{B}$ with source $s$, sink $t$, arcs $(s,k)$ of capacity $y_k$, arcs $(k,g)$ of infinite capacity for $g\in G(k)$, and arcs $(g,t)$ of capacity $C_g$. A cut of finite capacity whose source side contains the demands $S$ must also contain $G(S)$, since otherwise an infinite arc crosses it; including further gateways only adds capacity. The minimum cut capacity is therefore $\min_S\{\sum_{k\notin S}y_k+\sum_{g\in G(S)}C_g\}$, which equals $\sum_ky_k$ if and only if \eqref{eq:cut} holds for every $S$. By the max-flow min-cut theorem~\cite{ford1956maxflow} a flow saturating every arc $(s,k)$ then exists; mapping $f(k,g)$ to a path of $\cP_k$ that exits at $g$ yields a split that respects the feeders and, by hypothesis, every other edge. Replacing the capacities $y_k$ by $d_k$ and taking the minimum cut gives the expression for $U(\cP)$.
\end{IEEEproof}

With $S=\cK'$ and $G(\cK')=\{g\}$, \eqref{eq:cut} caps all demand that can only exit at $g$ by $C_g$, for every allocation objective. With a congested core the conditions remain necessary but are not sufficient.

\begin{theorem}[Gateway diversity attains the feeder bound]
\label{thm:feeder}
Suppose that, for every demand $k$ and every live gateway $g$, the candidate set $\cP_k$ contains a delay-feasible path $p_{k,g}$ that exits at $g$, and that every edge other than the gateway feeders has capacity at least $\sum_k d_k$. Then
\begin{equation}
U(\cP)=\min\Big\{\textstyle\sum_{k}d_k,\ \sum_{g\in\cG_{\rm live}}C_g\Big\}.
\label{eq:feeder}
\end{equation}
\end{theorem}
\begin{IEEEproof}
Under the hypotheses, $G(S)=\cG_{\rm live}$ for every non-empty $S$, and every non-feeder edge has capacity at least $\sum_kd_k$, so \cref{prop:cut}(b) applies. Its minimum over $S$ equals $\sum_kd_k$ for $S=\emptyset$ and $\sum_{k\notin S}d_k+\sum_gC_g\ge\sum_gC_g$ for $S\neq\emptyset$, with equality at $S=\cK$; hence $U(\cP)=\min\{\sum_kd_k,\sum_gC_g\}$. The flow of \cref{prop:cut} is realized on the delay-feasible paths $p_{k,g}$.
\end{IEEEproof}

\Cref{prop:cut,thm:feeder} quantify the difference between a narrow and a gateway-diverse candidate set: when the retained candidates of the remote demands concentrate on the nearest gateway, their service is capped by $C_{g_{\rm N}}$ for every split, whereas gateway diversity raises the cap to the aggregate feeder capacity. Full service of the offered demand additionally requires $B_k\ge a_k$. In the flow experiments of \cref{sec:eval} no bookings apply ($d_k=a_k$), and the aggregate feeder capacity exceeds three times the planned demand even after the loss of one gateway.

\subsection{Lexicographic Rate Allocation}
\label{sec:lex}
For fixed candidate sets, let $\bar y_k$ be the largest rate that demand $k$ can receive when it is the only demand in the network, subject to the per-edge limits below, and let $\hat a_k=\min\{d_k,\bar y_k\}$ be the attainable rate; demands with $\hat a_k=0$ receive $y_k=0$ and remain in all performance denominators, and classes without such demands are skipped. The non-critical classes $q\le q_{\rm h}$ may jointly use at most a fraction $\kappa<1$ of each edge, which reserves headroom for fast rerouting of critical traffic. Classes are processed in the order $q=Q,\dots,1$. Given the frozen values $y^\star_j$ of all demands of higher classes, class $q$ solves
\begin{align}
&\text{(A)}\ \ \eta^\star_q=\max_{\bm x\in\cF_q,\,\eta}\ \eta\quad\text{s.t. } y_k\ge\eta\,\hat a_k\ \ \forall k\in\cK_q, \label{eq:lexA}\\
&\text{(B)}\ \ \max_{\bm x\in\cF_q}\ \Phi_q(\bm x)-\beta\,\|\bm x_q-\bm x^{\rm prev}_q\|_1 \nonumber\\
&\qquad\ \text{s.t. } y_k\ge\eta^\star_q\hat a_k\ \ \forall k\in\cK_q, \label{eq:lexB}
\end{align}
where $\Phi_q(\bm x)=\sum_{k\in\cK_q}y_k-\lambda\sum_{k\in\cK_q,p}h(p)x_{kp}$ rewards throughput and penalizes hop count $h(p)$, $\bm x^{\rm prev}_q$ is the class-$q$ allocation of the previous snapshot, $\beta,\lambda>0$, and
\begin{equation}
\begin{aligned}
\cF_q=\Big\{\bm x\ge0:\ & \textstyle\sum_{k:\,q_k\ge q}\sum_{p\ni e}x_{kp}\le C_e\quad\forall e;\\
& \textstyle\sum_{k:\,q\le q_k\le q_{\rm h}}\sum_{p\ni e}x_{kp}\le\kappa C_e\\
& \qquad\forall e\ \ (q\le q_{\rm h});\ y_k\le d_k\ \forall k\in\cK_q;\\
& y_j=y^\star_j\ \forall j:\ q_j>q\Big\}.
\end{aligned}
\label{eq:Fq}
\end{equation}
The $\ell_1$ term is linearized with auxiliary variables $\xi_{kp}\ge\pm(x_{kp}-x^{\rm prev}_{kp})$, which turns (A) and (B) into linear programs. After (B), the values $y^\star_k$, $k\in\cK_q$, are frozen; the path rates of higher classes may change in later stages provided their totals remain at the frozen values.

\begin{theorem}[Feasibility, optimality and priority safety]
\label{thm:lex}
For fixed candidate sets, bookings and history, and non-empty active classes:
\begin{enumerate}
\item[(i)] every program (A) and (B) is feasible, and $0\le\eta^\star_q\le1$;
\item[(ii)] the frozen vector $\bm y^\star_q$ maximizes $\min_{k\in\cK_q}y_k/\hat a_k$ over all allocations that keep the higher classes at their frozen values, and among the maximizers it maximizes $\Phi_q-\beta\|\bm x_q-\bm x^{\rm prev}_q\|_1$;
\item[(iii)] (\emph{priority safety}) adding demands, or increasing offered rates, in classes below $q$ leaves the totals $y^\star_k$ unchanged for every $k$ with $q_k\ge q$, provided the LP solver returns the same solution on identical inputs;
\item[(iv)] $y^\star_k=d_k$ for all $k\in\cK_Q$ if and only if some split of class $Q$ alone on its candidate paths gives every class-$Q$ demand $d_k$ within the capacities $C_e$.
\end{enumerate}
\end{theorem}
\begin{IEEEproof}
(i) The proof proceeds by induction over $q=Q,Q-1,\dots,1$, with the hypothesis that the allocation $\bm x^{(q+1)}$ returned by the previous stage (the zero allocation before stage $Q$) satisfies the capacity constraints for the classes above $q$, the headroom constraint for the non-critical classes above $q$, and the frozen equalities. Extend $\bm x^{(q+1)}$ by $x_{kp}=0$ for all $k\in\cK_q$. The extension adds zero to every capacity and headroom sum, it satisfies $0=y_k\le d_k$ for $k\in\cK_q$, and it leaves the frozen totals unchanged; it therefore lies in $\cF_q$, and together with $\eta=0$ it is feasible for (A). The feasible set of (A) is a non-empty polyhedron on which $\eta$ is bounded, because the class is non-empty and $y_k\le d_k$; hence (A) attains its optimum. The optimal solution of (A) is feasible for (B), and the objective of (B) is bounded above by $\sum_{k\in\cK_q}d_k$, hence (B) attains its optimum, and its solution satisfies the induction hypothesis for the next stage. For the bound on $\eta^\star_q$, fix any $\bm x\in\cF_q$ and $k\in\cK_q$, and set all path rates of demands other than $k$ to zero. Every capacity and headroom sum decreases or stays equal; hence the rates $(x_{kp})_p$ are feasible for the single-demand problem that defines $\bar y_k$; hence $y_k\le\bar y_k$, and with $y_k\le d_k$ one obtains $y_k\le\hat a_k$. Since $\hat a_k>0$, every feasible $\eta$ satisfies $\eta\le y_k/\hat a_k\le1$.

(ii) By construction, (A) maximizes $\min_{k\in\cK_q}y_k/\hat a_k$ over $\cF_q$, which is exactly the set of allocations that respect capacities and headroom and keep the higher classes at their frozen totals. Program (B) maximizes the secondary objective over the subset of $\cF_q$ on which $\min_ky_k/\hat a_k\ge\eta^\star_q$, which is the set of maximizers of (A).

(iii) Let the instance be modified only in classes below $q$. For every $q'\ge q$, the programs (A) and (B) of class $q'$ involve the variables of classes $\ge q'$ only: lower-class rates appear in neither the constraints nor the objectives of $\cF_{q'}$, the normalizers $\hat a_k$ of classes $\ge q'$ are computed from single-demand problems that do not involve other demands, and $\bm x^{\rm prev}_{q'}$ is part of the history. Proceeding from $q'=Q$ downwards, the inputs of every stage $q'\ge q$ are therefore identical in the original and the modified instance, and the solver returns identical solutions, in particular identical frozen values.

(iv) At stage $Q$ there are no frozen constraints, and $\cF_Q$ is the set of class-$Q$ allocations that respect the capacities $C_e$ (the headroom constraint does not apply because $Q>q_{\rm h}$). If a split giving every class-$Q$ demand $d_k$ exists, then $\bar y_k\ge d_k$, hence $\hat a_k=d_k$ for all $k\in\cK_Q$, and this split attains $\eta=1$ in (A); by (i), $\eta^\star_Q=1$, and the constraint of (B) forces $y_k\ge d_k$, that is, $y_k=d_k$. Conversely, if $y^\star_k=d_k$ for all $k\in\cK_Q$, the stage-$Q$ solution is itself such a split.
\end{IEEEproof}

A common alternative is a single weighted program that maximizes $\sum_kw_{q_k}y_k-\lambda\sum_{k,p}h(p)x_{kp}$ with class weights $w_Q>\dots>w_1$. Its behaviour on long paths is characterized next.

\begin{proposition}[Inversions under fixed weights]
\label{prop:inversion}
Fix weights $w_Q>w_q$ with $q<Q$ and $\lambda>0$. Consider an edge of capacity $1$ shared by a class-$Q$ demand whose only path has $H$ hops and a class-$q$ demand whose only path has one hop, both with offered rate $1$. If $w_q>\lambda$ and $H>1+(w_Q-w_q)/\lambda$, the weighted program serves the class-$q$ demand fully and the class-$Q$ demand not at all, whereas the lexicographic split serves the class-$Q$ demand fully.
\end{proposition}
\begin{IEEEproof}
With rates $x_1$ and $x_2$ for the class-$Q$ and class-$q$ demands, the weighted program is $\max\{(w_Q-\lambda H)x_1+(w_q-\lambda)x_2:\ x_1+x_2\le1,\ 0\le x_1,x_2\le1\}$. Under the stated conditions $w_q-\lambda>0$ and $w_q-\lambda>w_Q-\lambda H$. For every feasible point with $x_1>0$ moving the rate $x_1$ to the second demand strictly increases the objective (if $x_1+x_2<1$, increasing $x_2$ also increases it). The unique optimum is therefore $x_1=0$, $x_2=1$. For the lexicographic split, a class-$Q$ split serving the demand fully exists ($x_1=1$), and \cref{thm:lex}(iv) yields $y_1=1$.
\end{IEEEproof}

Long remote paths are common in sparse constellations, which makes the condition of \cref{prop:inversion} practically relevant. Inversions disappear only for weights that grow with the instance:

\begin{theorem}[Instance-dependent weights]
\label{thm:weights}
Let $\cF$ be a non-empty polytope and $f_Q,\dots,f_1$ linear functions. There exists a finite $M^\star$, depending on $\cF$ and the $f_q$, such that for every $M\ge M^\star$ each maximizer of $W_M=\sum_qM^qf_q$ over $\cF$ is lexicographically optimal for $(f_Q,\dots,f_1)$. In general, no $M^\star$ independent of the instance exists.
\end{theorem}
\begin{IEEEproof}
Let $\mathcal{V}$ be the finite vertex set of $\cF$. If every vertex is lexicographically optimal, all of $\cF$ is optimal and any $M$ works; assume otherwise. The lexicographic optimum is obtained by maximizing $f_Q$ over $\cF$, then $f_{Q-1}$ over the resulting optimal face, and similarly for the remaining classes; each step maximizes a linear function over a face; therefore the set $\cF^{\rm lex}$ of lexicographic optima is a non-empty face of $\cF$, and its vertices $\mathcal{V}^{\rm lex}\subseteq\mathcal{V}$ share the same values of every $f_q$. Let $v^\star\in\mathcal{V}^{\rm lex}$. For every $v\in\mathcal{V}\setminus\mathcal{V}^{\rm lex}$, let $q(v)$ be the highest index with $f_{q(v)}(v)\neq f_{q(v)}(v^\star)$; lexicographic optimality of $v^\star$ implies $f_{q(v)}(v^\star)>f_{q(v)}(v)$. Define $\epsilon=\min_{v\in\mathcal{V}\setminus\mathcal{V}^{\rm lex}}[f_{q(v)}(v^\star)-f_{q(v)}(v)]>0$ and $F=\max_{q,v,v'\in\mathcal{V}}|f_q(v)-f_q(v')|$. For $M>1$,
\[
\begin{aligned}W_M(v^\star)-W_M(v)&\ge M^{q(v)}\epsilon-F\textstyle\sum_{q'<q(v)}M^{q'}\\&>M^{q(v)}\Big(\epsilon-\frac{F}{M-1}\Big),\end{aligned}
\]
which is positive for $M\ge M^\star=1+F/\epsilon$. For such $M$ every vertex outside $\mathcal{V}^{\rm lex}$ has a strictly smaller weighted value than $v^\star$. The set of maximizers of $W_M$ is a face of $\cF$ whose vertices attain the maximum, hence belong to $\mathcal{V}^{\rm lex}$; every maximizer is a convex combination of these vertices and lies in the face $\cF^{\rm lex}$. For the second statement, let $\cF={\rm conv}\{(\epsilon,0),(0,1)\}$, $f_2(x,y)=x$ and $f_1(x,y)=y$: the lexicographic optimum is $(\epsilon,0)$, but $M^2f_2+Mf_1$ prefers $(0,1)$ whenever $\epsilon<1/M$; hence no finite $M$ serves all instances~\cite{sherali1983}.
\end{IEEEproof}

Since $M^\star$ depends on hop counts, capacities and demands that change every minute, no fixed weighting is safe for all instances. The implementation relaxes each frozen total by $10^{-6}$\,Gb/s relative to its original frozen value (so the deviations do not accumulate across stages) and ends with a re-split that minimizes the peak ISL utilization with all totals fixed. Priority safety means the fixed-input invariance of class totals in (iii), not work conservation: large penalties in (B) can leave capacity to a lower class, and lower-class loads can change future candidate sets. \Cref{thm:lex}(ii) and \cref{lem:churn} describe stage (B); the final re-split preserves totals only. Each class requires two linear programs and the normalizers one program per demand, all of polynomial size in $|\cK|\max_k|\cP_k|$ and $|\cE|$; the normalizer programs are block-separable and are solved as one batched program. A complete decision for 198 satellites and 32 demands takes 0.032\,s on one CPU core with HiGHS~\cite{highs2018}. The floors and frozen totals of (A)--(B) can exclude the maximum-throughput split even without penalties; $U(\cP)$ and the relaxed reference of \cref{sec:eval} are therefore computed by separate programs.

\subsection{Mobility: Route Stability, Recovery and Access Changes}
A route change is a change of the main path of a flow (the path carrying its largest share) between consecutive snapshots; it is \emph{forced} if the previous main path no longer exists and \emph{avoidable} otherwise. \sparc{} retains the previous period's paths that are still valid, $\cP_k(t)\supseteq\{p\in\cP_k(t-1):p\text{ valid at }t\}$, which keeps the previous allocation available to (B).

\begin{lemma}[Churn bound]
\label{lem:churn}
If $\bm x^{\rm prev}$ (with the current higher-class totals) is feasible for stage (B) of class $q$, the optimal solution satisfies $\|\bm x^\star_q-\bm x^{\rm prev}_q\|_1\le[\Phi_q(\bm x^\star)-\Phi_q(\bm x^{\rm prev})]/\beta$.
\end{lemma}
\begin{IEEEproof}
Because $\bm x^{\rm prev}$ is feasible for (B) and its churn term equals zero, optimality of $\bm x^\star$ gives $\Phi_q(\bm x^\star)-\beta\|\bm x^\star_q-\bm x^{\rm prev}_q\|_1\ge\Phi_q(\bm x^{\rm prev})$. Rearranging and dividing by $\beta>0$ yields the claim; in particular, the right-hand side is non-negative.
\end{IEEEproof}

Within stage (B), traffic moves only for a net gain of at least $\beta$ per unit of $\ell_1$ change. Path retention does not by itself make $\bm x^{\rm prev}$ feasible, and the $\ell_1$ bound does not bound the number of main-path changes; the reduction in route changes in \cref{sec:eval} is empirical. 

An access link lasts at most one pass (\cref{lem:vis}, non-rotating Earth), and its expiry is scheduled by the orbit; with independent random outages of hazards $\nu_e$ a path fails at rate $\sum_{e\in p}\nu_e$, but scheduled expiries and correlated failures do not follow this model. Forced changes cannot be removed by the controller and can only be made fast and loss-free, which motivates the staged access change below.

After a gateway failure the split is re-solved over the surviving candidates: by \cref{thm:lex}(ii) and (iv), class $Q$ then receives at least the smallest normalized share of any feasible split over those paths, and is fully served if it is feasible alone on them, whereas by \eqref{eq:cut} a demand whose candidates all exit at the failed gateway receives zero until a candidate through another gateway is generated.

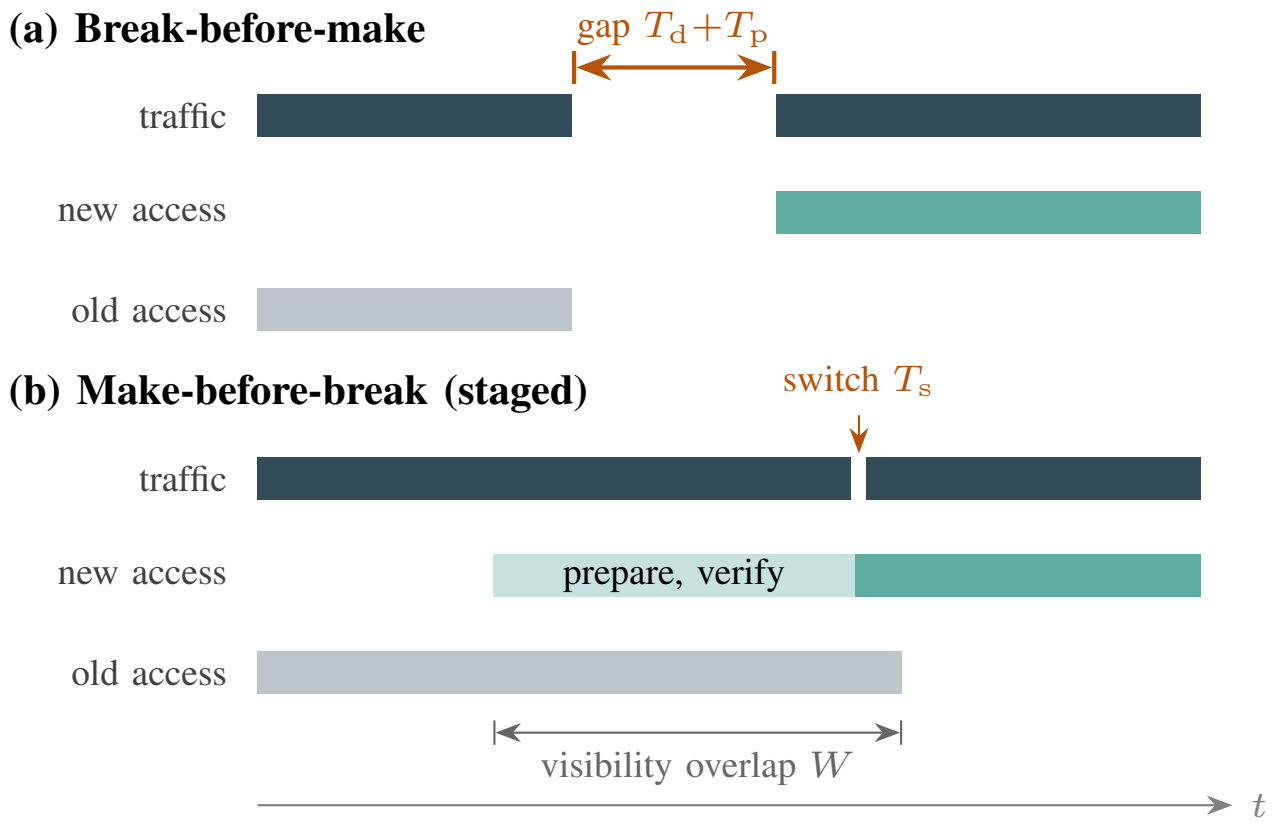
\begin{figure}[!htb]
\centering
\begin{tikzpicture}[font=\scriptsize,>=Stealth,x=0.52cm,y=0.40cm]
\def\lab#1#2{\node[anchor=east,text=black!75] at (-0.15,#1) {#2};}
\node[anchor=west,font=\footnotesize\bfseries] at (-3.4,9.6) {(a) Break-before-make};
\lab{8.2}{traffic}\lab{6.6}{new access}\lab{5.0}{old access}
\fill[cGrey!65] (0,4.65) rectangle (4,5.35);
\fill[cTeal!70] (6.6,6.25) rectangle (12,6.95);
\fill[cNavy!85] (0,7.85) rectangle (4,8.55); \fill[cNavy!85] (6.6,7.85) rectangle (12,8.55);
\draw[|<->|,cAmber,thick] (4,9.0)--(6.6,9.0) node[midway,above]{gap $T_{\rm d}{+}T_{\rm p}$};
\node[anchor=west,font=\footnotesize\bfseries] at (-3.4,3.6) {(b) Make-before-break (staged)};
\lab{2.2}{traffic}\lab{0.6}{new access}\lab{-1.0}{old access}
\fill[cGrey!65] (0,-1.35) rectangle (8.2,-0.65);
\fill[cTeal!25] (3,0.25) rectangle (7.6,0.95); \fill[cTeal!70] (7.6,0.25) rectangle (12,0.95);
\node at (5.3,0.6) {prepare, verify};
\fill[cNavy!85] (0,1.85) rectangle (7.55,2.55); \fill[cNavy!85] (7.75,1.85) rectangle (12,2.55);
\draw[->,cAmber] (7.65,3.25) node[above]{switch $T_{\rm s}$} -- (7.65,2.62);
\draw[|<->|,black!60] (3,-2.0)--(8.2,-2.0) node[midway,below]{visibility overlap $W$};
\draw[->,black!50] (0,-3.2)--(12.4,-3.2) node[right]{$t$};
\end{tikzpicture}
\caption{Access-change timing. (a) Break-before-make interrupts traffic for teardown plus preparation. (b) The staged change prepares the new path inside the visibility overlap $W$ and interrupts traffic only for the switch.}
\label{fig:staging}
\end{figure}

\emph{Staged access change.} When orbit prediction shows that a station's serving satellite will leave view, \sparc{} (1) attaches to the next satellite while the old access still carries traffic; (2) installs the routes and neighbour entries of the new path, including a changed next-hop address on its peer, and reads them back; (3) verifies admission and rate ceilings, tolerating rounding differences below 1\,kb/s; (4) switches traffic; and (5) releases the old access. A change that also requires a new ISL or a gateway-feeder change that cannot be prepared in time falls back to a normal update, and the interruption is recorded (\cref{fig:staging}).

\begin{proposition}[Access-change gap]
\label{prop:gap}
Let $W$ be the interval during which both satellites are visible, $T_{\rm p}$ the preparation and verification time, $T_{\rm s}$ the switch time, $T_{\rm d}$ the teardown time and $\Delta_{\rm pkt}$ the largest packet spacing. A change is \emph{stageable} if $W\ge T_{\rm p}+T_{\rm s}$ and it requires no new ISL or feeder. Let $I=T_{\rm s}$ for a stageable change and $I=T_{\rm d}+T_{\rm p}+T_{\rm s}$ otherwise. If packets are generated with gaps at most $\Delta_{\rm pkt}$, every packet sent outside one interval of length $I$ is delivered, and every delivered packet has delay in $[d_{\min},d_{\max}]$ on either path, the longest receipt gap satisfies
\begin{equation}
G\le I+2\Delta_{\rm pkt}+(d_{\max}-d_{\min}).
\label{eq:gap}
\end{equation}
\end{proposition}
\begin{IEEEproof}
For a stageable change, preparation runs inside $W$ while the old path carries traffic, so losses are confined to the switch, $I=T_{\rm s}$; otherwise no packet traverses either path during teardown, preparation and switch. The last send before the loss interval and the first send after it can each lie up to $\Delta_{\rm pkt}$ from the interval, so successful sends occur with gaps at most $L=I+2\Delta_{\rm pkt}$. Suppose a receipt-free interval $(a,b)$ had $b-a>L+d_{\max}-d_{\min}$. The send interval $(a-d_{\min},b-d_{\max})$ is then longer than $L$ and contains a successful send, whose arrival lies in $(a,b)$, a contradiction. Reordering across paths is allowed.
\end{IEEEproof}

Passes last minutes and a remote station typically sees several satellites, whereas preparation takes seconds; $W\gg T_{\rm p}$ therefore holds in the model. The bound grows with the delay difference between the old and new paths; measured gaps also contain queueing, transport back-off and emulator reconfiguration, and \cref{sec:eval} reports them directly.

\section{Federated Capacity Booking}
\label{sec:flbook}

\subsection{Optimal Booking}
Every $L_{\rm blk}$ minutes the controller reserves, for each site $i$ and class $c$, a rate for the block that begins $L_{\rm dec}$ minutes after the decision. Let $Y$ be the demand in a uniformly sampled minute of the block; for an uncongested class, that minute delivers $\min\{Y,B\}$. A quantile of this per-minute mixture differs in general from a quantile of the block mean: with two equally likely minutes of demand $0$ and $2$, the mean forecast $1$ is exact, yet booking $1$ leaves one unit unused in one minute and one unit unserved in the other. Let $\mathcal{I}$ be the information available at decision time, modelled as a $\sigma$-algebra, and $F_{Y\mid\mathcal{I}}$ the conditional distribution of $Y$ with $\E[Y]<\infty$. A booking rule is an $\mathcal{I}$-measurable $B\ge0$, and its expected delivered and unused amounts are
\begin{equation}
\mathsf{D}(B)=\E[\min\{Y,B\}],\qquad\mathsf{U}(B)=\E[(B-Y)^+].
\label{eq:DU}
\end{equation}

\begin{theorem}[Optimal booking frontier]
\label{thm:frontier}
Write $B_\tau=F^{-1}_{Y\mid\mathcal{I}}(\tau)=\inf\{b:F_{Y\mid\mathcal{I}}(b)\ge\tau\}$. Part (ii) holds for any conditional law with $\E[Y]<\infty$; parts (i) and (iii) assume that $F_{Y\mid\mathcal{I}}$ is continuous and strictly increasing on its support.
\begin{enumerate}
\item[(i)] For every $u\in(0,\bar u)$, where $\bar u=\sup_{\tau<1}\mathsf{U}(B_\tau)$, there is a level $\tau(u)$, common to all realizations of $\mathcal{I}$, such that $B_{\tau(u)}$ solves $\max_B\mathsf{D}(B)$ subject to $\mathsf{U}(B)\le u$ over all $\mathcal{I}$-measurable rules. The frontier $u\mapsto\mathsf{D}^\star(u)$ is non-decreasing and concave.
\item[(ii)] For costs $c_{\rm u},c_{\rm o}>0$, $B_\tau$ with $\tau=c_{\rm u}/(c_{\rm u}+c_{\rm o})$ minimizes $\E[c_{\rm u}(Y-B)^++c_{\rm o}(B-Y)^+]=(c_{\rm u}+c_{\rm o})\E[\mathcal{L}_\tau(Y,B)]$, with the pinball loss $\mathcal{L}_\tau(y,\hat y)=\max\{\tau(y-\hat y),(\tau-1)(y-\hat y)\}$.
\item[(iii)] If $\mathcal{I}\subseteq\mathcal{I}'$, then $\mathsf{D}^\star_{\mathcal{I}'}(u)\ge\mathsf{D}^\star_{\mathcal{I}}(u)$ for every $u$.
\end{enumerate}
\end{theorem}
\begin{IEEEproof}
(ii) Conditionally on $\mathcal{I}$, the function $g(b)=\E[c_{\rm u}(Y-b)^++c_{\rm o}(b-Y)^+\mid\mathcal{I}]$ is finite and convex in $b$, with left and right derivatives $g'_-(b)=(c_{\rm u}+c_{\rm o})F(b^-)-c_{\rm u}$ and $g'_+(b)=(c_{\rm u}+c_{\rm o})F(b)-c_{\rm u}$, where $F=F_{Y\mid\mathcal{I}}$ (differentiate under the expectation by dominated convergence, the atom at $b$ contributing to the right derivative only). A point $b$ minimizes the convex function $g$ if and only if $g'_-(b)\le0\le g'_+(b)$, that is, $F(b^-)\le\tau\le F(b)$, and $b=F^{-1}(\tau)$ satisfies these inequalities by the definition of the generalized inverse; atoms are therefore allowed, and the minimizer is unique when $F$ is strictly increasing~\cite{arrow1951newsvendor}. Minimizing pointwise in the realization of $\mathcal{I}$ minimizes the expectation over all $\mathcal{I}$-measurable rules. The identity with the pinball loss follows from $c_{\rm u}(y-b)^++c_{\rm o}(b-y)^+=(c_{\rm u}+c_{\rm o})\mathcal{L}_\tau(y,b)$, verified separately for $y\ge b$ and $y<b$.

(i) Since $\min\{Y,B\}=Y-(Y-B)^+$, maximizing $\mathsf{D}$ is equivalent to minimizing $\mathsf{S}(B)=\E[(Y-B)^+]$. The map $\tau\mapsto\mathsf{U}(B_\tau)$ is continuous by dominated convergence and non-decreasing, with $\mathsf{U}(B_\tau)\to0$ as $\tau\to0$; hence for $u\in(0,\bar u)$ there is $\tau(u)\in(0,1)$ with $\mathsf{U}(B_{\tau(u)})=u$. Set $\mu=(1-\tau(u))/\tau(u)$; applying (ii) with $c_{\rm u}=1$ and $c_{\rm o}=\mu$ shows that $B_{\tau(u)}$ minimizes $\mathsf{S}(B)+\mu\,\mathsf{U}(B)$. For any rule $B$ with $\mathsf{U}(B)\le u$,
\[
\begin{aligned}\mathsf{S}(B)&\ge\mathsf{S}(B_{\tau(u)})+\mu\big(\mathsf{U}(B_{\tau(u)})-\mathsf{U}(B)\big)\\&=\mathsf{S}(B_{\tau(u)})+\mu\big(u-\mathsf{U}(B)\big)\ge\mathsf{S}(B_{\tau(u)}),\end{aligned}
\]
which proves optimality. Monotonicity of $\mathsf{D}^\star$ holds because the feasible set grows with $u$. For concavity, let $B_1$ and $B_2$ be optimal for $u_1$ and $u_2$ and let $\theta\in[0,1]$. The rule $B_\theta=\theta B_1+(1-\theta)B_2$ is $\mathcal{I}$-measurable; convexity of $b\mapsto(b-y)^+$ gives $\mathsf{U}(B_\theta)\le\theta u_1+(1-\theta)u_2$, and concavity of $b\mapsto\min\{y,b\}$ gives $\mathsf{D}(B_\theta)\ge\theta\mathsf{D}^\star(u_1)+(1-\theta)\mathsf{D}^\star(u_2)$. Hence $\mathsf{D}^\star(\theta u_1+(1-\theta)u_2)\ge\theta\mathsf{D}^\star(u_1)+(1-\theta)\mathsf{D}^\star(u_2)$.

(iii) Every $\mathcal{I}$-measurable rule is $\mathcal{I}'$-measurable; hence the feasible set under $\mathcal{I}'$ contains the feasible set under $\mathcal{I}$.
\end{IEEEproof}

\Cref{thm:frontier}(iii) states that more information enlarges the class of admissible rules; it does not imply that a fitted predictor with more features outperforms a given competitor. The model ignores network congestion: when routing capacity binds, delivery is below $\min\{Y,B\}$. \Cref{thm:frontier} has three consequences for design. A booking proportional to recent traffic, $B=\gamma\bar a^{(10)}$, is a conditional quantile at every level if the conditional law of $Y$ is a scale family in $\bar a^{(10)}$; mission bursts, which recent traffic does not reveal, make such rules suboptimal in the evaluated traffic model, although a single proportional rule can match one quantile in other models. The forecaster should be trained with the pinball loss on the booked quantity, per class and block, rather than on a site total. Finally, additional information can only raise the frontier, and under a notice model its value saturates:

\begin{corollary}[Notice lead time]
\label{cor:notice}
Suppose that a mission starting at time $m$ is announced by a notice issued at $m-\ell$, that the content of the notice does not depend on $\ell$, that advancing the notice changes no other decision-time information, and that demand in blocks outside the mission interval is conditionally independent of the notice given the other decision-time information. Let $\mathcal{I}_\ell(t)$ denote the information at decision epoch $t$. Then, under the model of \cref{thm:frontier}, the optimal frontier is non-decreasing in $\ell$, and it is constant in $\ell$ for $\ell\ge L_{\rm dec}+L_{\rm blk}$.
\end{corollary}
\begin{IEEEproof}
For $\ell\le\ell'$ the notice is issued no later under $\ell'$; consequently, every notice available at epoch $t$ under $\ell$ is also available under $\ell'$, which gives $\mathcal{I}_\ell(t)\subseteq\mathcal{I}_{\ell'}(t)$ and, by \cref{thm:frontier}(iii), monotonicity. A block decided at epoch $t$ covers $[t+L_{\rm dec},t+L_{\rm dec}+L_{\rm blk})$ and overlaps the mission only if $t+L_{\rm dec}+L_{\rm blk}>m$, that is, $t>m-L_{\rm dec}-L_{\rm blk}$. If $\ell\ge L_{\rm dec}+L_{\rm blk}$, then $t>m-\ell$ for every such epoch, and the notice is available at every decision that concerns the mission, for every lead $\ell'\ge\ell$. For blocks outside the mission interval, conditional independence gives the same conditional law of $Y$ with or without the notice. The conditional laws relevant to every booking are therefore identical for all $\ell'\ge\ell$, and the frontier does not change.
\end{IEEEproof}

\emph{Site-level forecasts.} Neural forecasts of 20-minute site totals reach 7.8--8.4\% normalized error (\cref{tab:fcast}), against 10.7--12.1\% for simple rules, but they predict one number per site, summed over classes and averaged over 20 minutes, which is not an $\mathcal{I}$-conditional quantile of the booked quantity. In the first controller loop they gave no gain at equal cost: even a perfect 21-minute site mean, split over classes, left 9.7\% of traffic short, against 9.5\% for booking from the last ten minutes (project controller study; not a separate published trace). All methods in \cref{tab:fcast} under-predict busy periods, which begin with missions that recent traffic cannot reveal.

\begin{table}[!htb]
\centering
\caption{Site-Level Traffic Forecasts 10--30\,min Ahead (15 Test Days; Mean $\pm$ Std.\ over Five Data Seeds)}
\label{tab:fcast}
\setlength{\tabcolsep}{3pt}
\begin{tabular}{@{}lccc@{}}
\toprule
Method & Error (\%) & Busy MAE (Mb/s) & Busy bias (Mb/s)\\
\midrule
Keep latest value & 12.13 $\pm$ 0.18 & 24.41 & $-12.09$\\
Schedule-aware rule & 11.03 $\pm$ 0.20 & 24.26 & $-10.84$\\
Pooled linear model & 10.65 $\pm$ 0.18 & 29.75 & $-27.77$\\
Neural, local & 7.84 $\pm$ 0.17 & 20.96 & $-17.04$\\
Neural, central & 7.84 $\pm$ 0.17 & 21.05 & $-16.64$\\
Neural, FedAvg~\cite{fedavg2017} & 8.35 $\pm$ 0.25 & 22.35 & $-14.53$\\
Neural, FedProx~\cite{fedprox2020} & 8.16 $\pm$ 0.20 & 22.51 & $-15.65$\\
Neural, FedPer~\cite{fedper2019} & 8.10 $\pm$ 0.25 & 20.72 & $-16.03$\\
\bottomrule
\end{tabular}
\end{table}

\subsection{FL-Book, Coverage Guard and Link Warnings}
FL-Book approximates the conditional quantiles of \cref{thm:frontier} for each site $i$, class $c$ and level $\tau\in\mathcal{T}=\{0.5,0.6,0.7,0.8,0.9,0.95\}$ by
\begin{equation}
\hat B^{(\tau)}_{ic}=m^{(\tau)}_{ic}(\bm z_{it};\bm\theta,\bm\varphi_i)\cdot\bar a^{(10)}_{ic}(t),
\label{eq:flbook}
\end{equation}
where $\bm z_{it}$ contains the last 15 minutes of traffic per class, three earlier 15-minute means, the time of day and the features of notices already received, $\bar a^{(10)}_{ic}$ is the mean of the last ten minutes, and the multipliers are non-decreasing in $\tau$ by construction, which prevents quantile crossing. The multiplicative form books nothing when $\bar a^{(10)}_{ic}=0$, whatever the notice; every generated class keeps at least 20\% of its busy-hour rate, so this does not arise here, but an idle class would need an additive term. Two shared layers of 128 units ($\bm\theta$) feed a site-specific output layer ($\bm\varphi_i$). With $N$ sites, local data sets of size $n_i$, $n=\sum_in_i$, and empirical pinball risks $\hat R_i$, training targets the personalized objective
\begin{equation}
\begin{gathered}
\min_{\bm\theta}\ \sum_{i=1}^{N}\frac{n_i}{n}\,\min_{\bm\varphi_i}\ \hat R_i(\bm\theta,\bm\varphi_i),\\
\hat R_i(\bm\theta,\bm\varphi_i)=\frac{1}{n_i|\mathcal{T}|}\sum_{\ell=1}^{n_i}\sum_{\tau\in\mathcal{T}}\mathcal{L}_\tau\big(Y_{i\ell},\hat B^{(\tau)}_{i\ell}\big).
\end{gathered}
\label{eq:fedper_obj}
\end{equation}
In each round every site performs local epochs from the shared $\bm\theta^{(r)}$ and its private $\bm\varphi_i$, and the coordinator aggregates only the shared layers, $\bm\theta^{(r+1)}=\sum_i(n_i/n)\bm\theta_i^{(r+1)}$, as in FedPer~\cite{fedper2019} with FedAvg weighting~\cite{fedavg2017}. With $|\bm\theta|=29{,}184$ single-precision parameters, each round transfers 114\,KiB per site in each direction, and raw traffic and notices never leave a site. Training runs for 40 rounds, and the round is selected on validation days.

\emph{Equal-cost evaluation.} With $A_{kt}$ the allocation computed from the bookings and $Y_{kt}$ the offered traffic of demand $k$ in minute $t$ of a replay window $w$, methods are compared through
\begin{equation}
\delta_w=\frac{\sum_{t,k}\min\{A_{kt},Y_{kt}\}}{\sum_{t,k}Y_{kt}},\qquad s_w=\frac{\sum_{t,k}(A_{kt}-Y_{kt})^+}{\sum_{t,k}Y_{kt}},
\label{eq:metric}
\end{equation}
averaged over windows: the delivered fraction and the unused allocation, both normalized by \emph{actual} demand. The baseline books $\gamma\bar a^{(10)}$ with $\gamma\in\{1.0,1.1,1.2\}$ and receives no notices, and $\tilde\delta_{\rm base}(s)$ denotes its piecewise-linear frontier. For each FL-Book level whose unused allocation lies within the baseline's range, the gain is
\begin{equation}
\Gamma(s)=\delta_{\rm FL}(s)-\tilde\delta_{\rm base}(s),
\label{eq:gain}
\end{equation}
and the mean and range of $\Gamma$ over those levels are reported; interpolation is restricted to the measured range and is descriptive rather than a policy selected on validation data. Because FL-Book sees notices that the baseline does not, a notice-aware local model (same architecture, no federation, $\tau=0.7$) serves as the equal-information comparator, against which the federated frontier is interpolated at the local model's own cost. For busy periods (minutes at or above the site's training-period 90th percentile) the gain is weighted by busy-traffic volume, which prevents a window with a single busy minute from dominating the average.

\emph{Coverage guard.} A separate task protects an upper forecast of the \emph{site-total} mean demand at offsets of 10 to 30 minutes, which supports capacity planning but does not calibrate the five-minute FL-Book bookings. Issued forecast level and quantile spread define states, and a fitted non-negative correction per site and state raises the upper forecast, subject to empirical coverage constraints on historical busy and ordinary periods; the guard does not observe the future busy/ordinary label when it issues a forecast. Serial dependence and the fitted correction preclude a finite-sample conformal guarantee~\cite{vovk2005,romano2019cqr}; coverage is therefore assessed on two later held-out periods with the guard frozen (\cref{sec:eval}).

\emph{Link-removal warnings.} A learned alternative to the orbit-predicted $r_e$ in \eqref{eq:weight} is a spatio-temporal graph network over the ISL graph~\cite{yu2018stgcn} that combines the geometry and age of each link with its neighbourhood over recent minutes, followed by a frozen correction on link type, age and geometry. Both models were frozen before evaluation on a fresh simulated day (\cref{tab:stgnn}). Five minutes ahead, at a threshold of 0.3 selected by balanced accuracy on a validation day, the corrected model detects 98.9\% of removals with 6.5\% false alarms; one minute ahead it detects 86.9\% with 7.0\% false alarms. The routing results of \cref{sec:eval} use the orbit-predicted persistence risk only.

\begin{table}[!htb]
\centering
\caption{Brier Score of Link-Removal Warnings Within 1--10\,min}
\label{tab:stgnn}
\begin{tabular}{@{}lcc@{}}
\toprule
Method & Validation day & Fresh day\\
\midrule
Keep current link & 0.33969 & 0.34000\\
One historical rate & 0.21028 & 0.21038\\
Link type and observed age & 0.06803 & 0.06793\\
ST-GNN & 0.02894 & 0.02883\\
ST-GNN with frozen correction & 0.02677 & 0.02681\\
\bottomrule
\end{tabular}
\end{table}

\section{Performance Evaluation}
\label{sec:eval}

\subsection{Case Study, Baselines and Methodology}
\emph{Reproducibility.} The controller, the flow simulator, the packet emulator, the forecasting and federated-learning code, the frozen scenario inputs, and the saved results of the runs reported below are publicly available, together with the scripts that regenerate them~\cite{leohsn_code}.

The evaluation considers a high-latitude deployment of 198 satellites in two shells modelled on public Telesat Lightspeed parameters~\cite{delportillo2019}: 78 satellites at 1015\,km and $99^\circ$, and 120 at 1325\,km and $50.9^\circ$, with $T=4$, $\rho_{\max}=5000$\,km, $\delta=80$\,km and $\varepsilon_{\min}=10^\circ$. By \cref{lem:vis}, $\lambda_{\max}=21.9^\circ$ and $25.4^\circ$ and passes last at most 12.8 and 15.8\,min in the two shells. Four remote sites (Alert, Resolute, Iqaluit and Inuvik in the Canadian Arctic, up to $82.5^\circ$\,N) send traffic to three southern destinations through five gateways, four with 2\,Gb/s each and a northern gateway with 1\,Gb/s, varied from 0.5 to 2\,Gb/s. Thirty-two demands form five classes: C2 (12 demands, 80\,ms budget), intelligence, surveillance and reconnaissance (8, 120\,ms), telemetry (4, 200\,ms), bulk (4) and best effort (4). The busy-hour total is 936.7\,Mb/s ($1\times$), and the network is stressed at $3\times$. Seven scenarios are evaluated: S1 normal operation; S2 loss of a southern gateway; S3 loss of two satellites; S4 a traffic surge; S5 = S2+S3+S4; S6 ISL failures; and S7 heavy rain (capacity reduction). Non-critical classes may use $\kappa=0.9$ of each edge, and $L_{\rm dec}=10$\,min, $L_{\rm blk}=5$\,min. Traffic volumes and capacities are planning assumptions.

\emph{Baselines.} \textbf{TinyLEO}~\cite{tinyleo2025} denotes the traffic-driven model-predictive ISL planner with own-cell access, a fixed destination gateway and minimum-delay single-path routing. \textbf{WP-TE} denotes an in-project weighted-priority baseline on the topology of \cref{alg:tl4} with own-cell access: a priority-ordered path search with a 25\,ms-per-hop delay proxy and a fixed gateway per demand, followed by a single weighted linear program, in the spirit of weighted multi-class practice~\cite{b4,swan}. \textbf{MMF-TE} denotes max-min fair traffic engineering~\cite{danna2012maxmin} by approximate progressive filling without class ordering, on the topology and visibility-based access of \sparc{} and on the same candidate-path policy as \sparc{} without gateway diversity (alternates toward any live gateway). Only the comparison of MMF-TE with that ablation isolates the allocation rule; the headline comparisons are system comparisons that change several components at once.

\emph{Flow simulator.} Every demand is evaluated at every minute of a two-hour window with the controller in the loop. Each seed fixes the orbit start and the traffic realization and is shared by all methods, with 30 matched seeds per configuration; event schedules in S2--S5 are fixed by the scenario definition. ``Delivered traffic'' denotes the mean per-minute delivered fraction, the mean over minutes of the delivered-to-offered ratio, which differs from the volume-weighted fraction when demand varies. Paired comparisons use two-sided Wilcoxon signed-rank tests~\cite{wilcoxon1945} on seed-level differences with Holm adjustment within each family of seven scenarios~\cite{holm1979}, and effect sizes are reported with 95\% paired $t$ intervals over the 30 seed differences; minutes within a run are not treated as replicates. A priority inversion is a demand-snapshot in which a higher-class demand is not fully served although every saturated resource on one of its candidate paths carries lower-class traffic; a method can have no inversions and still serve C2 poorly. Recovery time is the number of minutes until both the total and the C2 delivered fractions return to within one point of their means over the five preceding snapshots (the first qualifying snapshot counts as zero; non-recovery is scored to the end of the window and is right-censored); a zero indicates no measurable drop, not zero detection time, and a low score for a method that delivers little before the event is not comparable with restoring near-full service.

\emph{Packet emulator.} An isolated Ubuntu 22.04 virtual machine (Linux 6.8, four vCPUs) runs the 198 satellites, seven ground stations, five gateways and three destinations as 213 network namespaces. Paths are installed as SRv6 segment lists~\cite{rfc8986} and rates as hierarchical token-bucket ceilings at each one-minute snapshot. Continuous TCP and UDP traffic runs throughout, with 20-second tagged windows for sent rate, delivered rate and one-way delay; C2 loss and receipt gaps are measured over the entire run, and two independent scripts verify every run. Three emulator artefacts (header overhead, address-resolution delay, premature rate reductions) were removed during validation. A receipt gap spans an emulated access change and includes packet spacing; it is not a radio handover time.

\emph{Booking data.} Site traffic is produced by a mission-driven generator with daily profiles, class mixes and mission bursts. FL-Book trains on days 77--90, selects the round on days 91--105 and is tested in the controller on days 106--120, on three traffic seeds. The coverage guard trains on days 1--90, is fitted on days 91--180 and tuned on days 181--210.

\subsection{Connectivity, Throughput and Service Quality}
\begin{figure}[!htb]
\centering
\includegraphics[width=0.9\columnwidth]{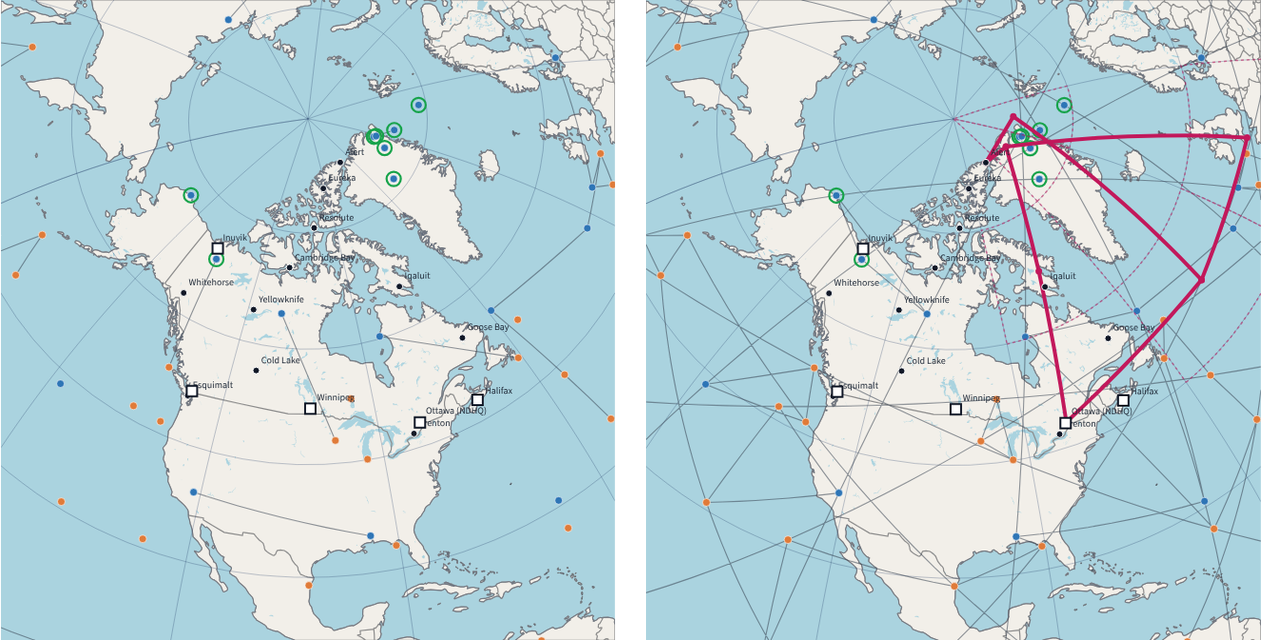}
\caption{One snapshot. Left: TinyLEO's traffic-driven ISL plan, with no route from Alert. Right: \sparc, with the C2 route from Alert to Ottawa highlighted. Green rings mark satellites visible from Alert.}
\label{fig:maps}
\end{figure}

\Cref{tab:tl4} and \cref{fig:maps} compare the topologies. TinyLEO's traffic-driven plan leaves 79 satellites without a link, and on real packets the four C2 pairs answered at 0, 0, 76 and 96 of 180 sampled snapshots. With \cref{alg:tl4} and visibility-based access the graph is connected without a bridge in every minute of 11 orbit starts $\times$ 120 minutes, and all four pairs answered at all 180 snapshots, sampled in six 30-snapshot segments (2160 of 2160 echo replies, round-trip times 83--114\,ms). \Cref{alg:tl4} activates more links, so the comparison is not made at equal optical power.

\begin{table}[!htb]
\centering
\caption{Topology and Access: TinyLEO vs.\ \sparc{} (11 Orbit Starts $\times$ 120 min)}
\label{tab:tl4}
\begin{tabular}{@{}lcc@{}}
\toprule
Measure & TinyLEO & \sparc\\
\midrule
ISLs per minute & 116 & 382\\
Satellites with no ISL & 79 & 0\\
Connected components & 95 & 1\\
Maximum terminals per satellite & 3 & 4\\
ISLs newly selected per minute & 46 & 30\\
C2 pairs reachable (packet snapshots) & 0--96 of 180 & 180 of 180\\
\bottomrule
\end{tabular}
\end{table}

\begin{table}[!htb]
\centering
\caption{Delivered Traffic (\%) at $3\times$ Load (30 Matched Seeds)}
\label{tab:scen}
\setlength{\tabcolsep}{4pt}
\begin{tabular}{@{}lccccc@{}}
\toprule
Scenario & TinyLEO & WP-TE & MMF-TE & \sparc & $\bar U$\\
\midrule
S1 Normal & 3.8 & 47.5 & 71.7 & \textbf{99.9} & 100\\
S2 Gateway lost & 2.7 & 31.1 & 71.7 & \textbf{99.9} & 100\\
S3 Satellites lost & 3.8 & 46.9 & 72.1 & \textbf{99.9} & 100\\
S4 Surge & 3.8 & 47.5 & 61.6 & \textbf{99.7} & 100\\
S5 Combined & 2.7 & 31.3 & 62.3 & \textbf{99.7} & 100\\
S6 ISL failures & 3.6 & 46.6 & 71.9 & \textbf{100.0} & 100\\
S7 Rain & 3.7 & 47.0 & 71.5 & \textbf{99.9} & 100\\
\bottomrule
\end{tabular}
\end{table}

\begin{figure}[!htb]
\centering
\begin{tikzpicture}
\begin{axis}[paperbar, width=\columnwidth, height=3.5cm, bar width=4.2pt,
  ymin=0, ymax=105, ylabel={Delivered traffic (\%)}, ytick={0,20,40,60,80,100},
  symbolic x coords={S1,S2,S3,S4,S5,S6,S7}, xtick=data, enlarge x limits=0.08,
  legend style={at={(0.5,1.03)}, anchor=south, legend columns=4, column sep=3pt}, legend cell align=left]
\addplot[fill=cGrey!70, draw=none] coordinates {(S1,4.1)(S2,2.7)(S3,4.0)(S4,4.1)(S5,2.8)(S6,4.2)(S7,4.1)};
\addplot[fill=cSky, draw=none] coordinates {(S1,47.5)(S2,31.1)(S3,46.9)(S4,47.5)(S5,31.3)(S6,46.6)(S7,47.0)};
\addplot[fill=cSand, draw=none] coordinates {(S1,73.4)(S2,73.4)(S3,73.7)(S4,62.7)(S5,63.3)(S6,73.9)(S7,72.4)};
\addplot[fill=cTeal, draw=none] coordinates {(S1,99.94)(S2,99.94)(S3,99.95)(S4,99.68)(S5,99.67)(S6,99.96)(S7,99.92)};
\legend{TinyLEO, WP-TE, MMF-TE, SPARC}
\end{axis}
\end{tikzpicture}
\caption{Delivered traffic at $3\times$ load by scenario (\cref{tab:scen}).}
\label{fig:scen}
\end{figure}
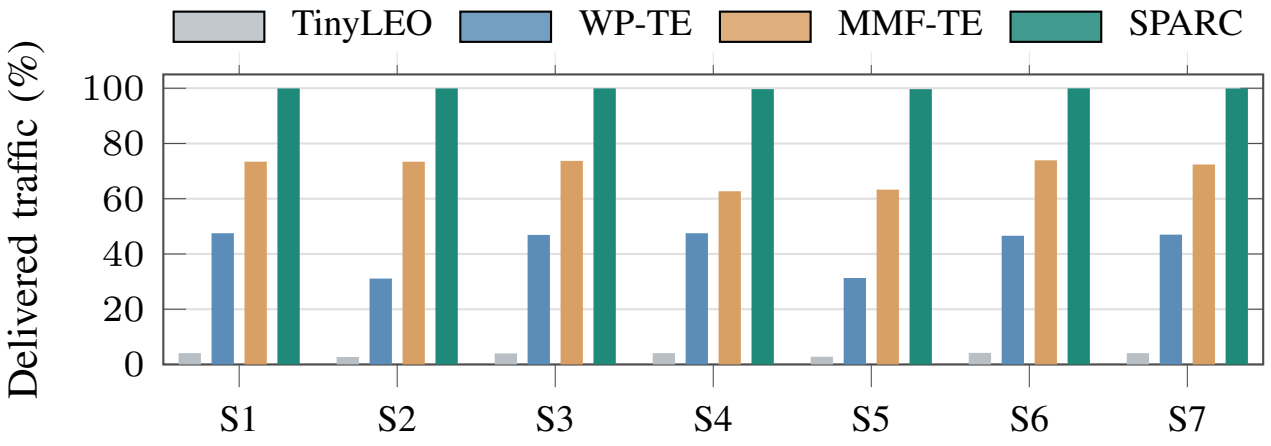

\begin{table*}[!t]
\centering
\caption{Controlled decomposition on TL4 at $3\times$ (\% of offer, 30 matched seeds). \sparc{} in \cref{tab:scen} is the sticky configuration (retained paths and stability penalties).}
\label{tab:decomp}
\setlength{\tabcolsep}{3.5pt}
\begin{tabular*}{\textwidth}{@{\extracolsep{\fill}}lcccccc@{}}
\toprule
Scenario & TinyLEO & WP-TE & MMF-TE & Base & Spread & Sticky\\
\midrule
S1 Normal & 3.8 & 47.5 & 71.7 & 71.7 & 99.7 & 99.9\\
S2 Gateway lost & 2.7 & 31.1 & 71.7 & 71.7 & 99.7 & 99.9\\
S3 Satellites lost & 3.8 & 46.9 & 72.1 & 72.1 & 99.7 & 99.9\\
S4 Surge & 3.8 & 47.5 & 61.6 & 61.6 & 99.4 & 99.7\\
S5 Combined & 2.7 & 31.3 & 62.3 & 62.3 & 99.3 & 99.7\\
S6 ISL failures & 3.6 & 46.6 & 71.9 & 71.9 & 99.7 & 100.0\\
S7 Rain & 3.7 & 47.0 & 71.5 & 71.5 & 99.7 & 99.9\\
\bottomrule
\end{tabular*}
\end{table*}

\Cref{tab:scen,tab:decomp,fig:scen} report delivered traffic at $3\times$. TinyLEO delivers 3--4\% because the topology is disconnected for most remote traffic. WP-TE delivers 31--48\% and MMF-TE 62--72\%, whereas \sparc{} delivers 99.7--100\%. The relaxed reference $\bar U$, a lexicographic arc-flow program on the cell graph with all paths, any visible entry and any live gateway, no delay budget and no headroom, delivers all offered traffic in every scenario and thus coincides with the trivial bound. The advantage over every baseline is significant in all seven scenarios after Holm adjustment. At $1\times$, all methods on the \sparc{} topology except WP-TE deliver about 100\%, and the differences emerge only when gateways are stressed.

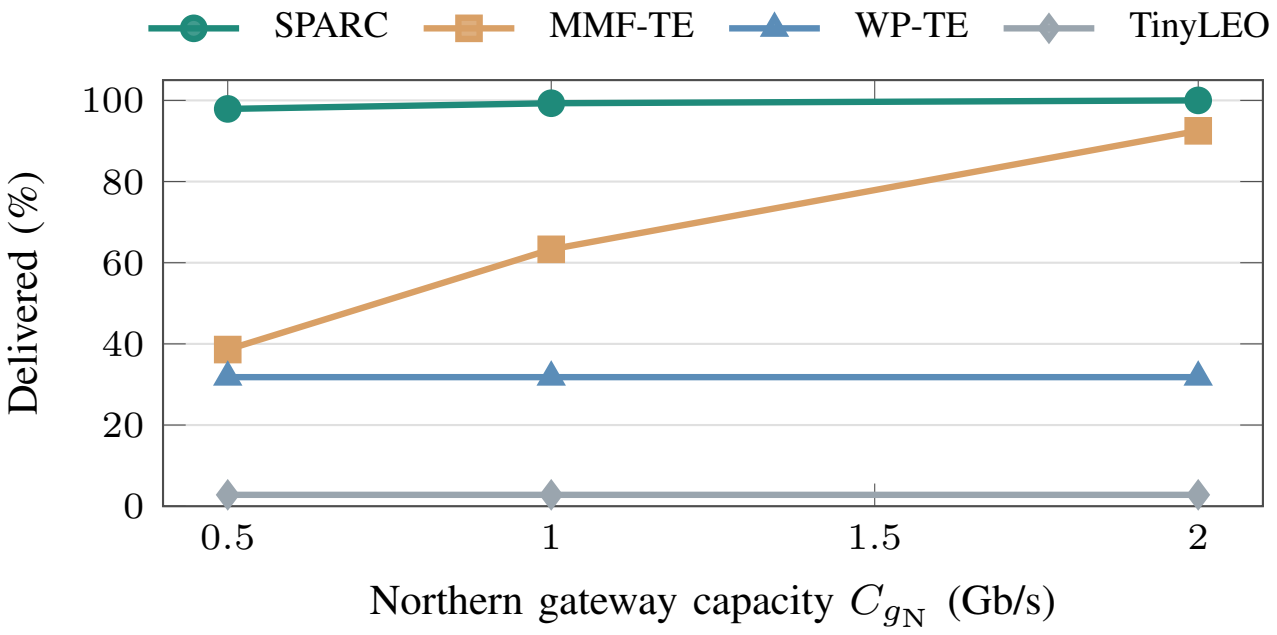
\begin{figure}[!htb]
\centering
\begin{tikzpicture}
\begin{axis}[width=\columnwidth, height=4.4cm, xmin=0.4, xmax=2.1, ymin=0, ymax=105,
  xlabel={Northern gateway capacity $C_{g_{\rm N}}$ (Gb/s)}, ylabel={Delivered (\%)}, ymajorgrids, xtick={0.5,1,1.5,2}, ytick={0,20,40,60,80,100},
  legend style={at={(0.5,1.03)}, anchor=south, legend columns=4, column sep=4pt}, legend cell align=left]
\addplot[cTeal, very thick, mark=*, mark options={fill=cTeal}] coordinates {(0.5,97.9)(1.0,99.3)(2.0,100.0)};
\addplot[cSand, very thick, mark=square*, mark options={fill=cSand}] coordinates {(0.5,38.6)(1.0,63.3)(2.0,92.5)};
\addplot[cSky, very thick, mark=triangle*, mark options={fill=cSky}] coordinates {(0.5,31.8)(1.0,31.8)(2.0,31.8)};
\addplot[cGrey, very thick, mark=diamond*, mark options={fill=cGrey}] coordinates {(0.5,2.8)(1.0,2.8)(2.0,2.8)};
\legend{SPARC, MMF-TE, WP-TE, TinyLEO}
\end{axis}
\end{tikzpicture}
\caption{Delivered traffic against the northern gateway capacity (S5, $3\times$). In this sweep the route-stability term of \sparc{} is disabled; it adds 0.2--0.3 points at $3\times$.}
\label{fig:north}
\end{figure}

\Cref{tab:ablation} separates the components in S5. On fixed candidate paths, replacing max-min filling (MMF-TE) by the lexicographic split leaves the total at 62.3\% but raises C2 delivery from 63.0\% to 99.99\% (paired gain 37.0 points, 95\% interval 35.4--38.6): priority decides \emph{who} is served at a fixed bottleneck. Gateway diversity together with a change of the final re-split penalty then raises the total by 37.05 points (35.49--38.62; the two effects were not separated), and the stability term adds 0.326 points (0.258--0.394, all 30 differences positive). \sparc{} on TinyLEO's ISL plan still delivers 97.5\%, and TinyLEO's routing on \cref{alg:tl4} only 9.6\%: the full-stack contrast is not due to the ISL planner alone. Varying $C_{g_{\rm N}}$ over 0.5, 1 and 2\,Gb/s in S5 (30 seeds per point, stability term disabled): without gateway diversity (MMF-TE, and equally the lexicographic split on the same paths) delivery falls from 92.3\% at 2\,Gb/s to 38.1\% at 0.5\,Gb/s, consistent with \cref{prop:cut}, whereas the gateway-diverse split remains at 97.9--99.9\%, as \cref{thm:feeder} suggests when its coverage and uncongested-core premises hold; WP-TE is insensitive to $C_{g_{\rm N}}$ because its fixed gateways and weighted split limit it elsewhere (\cref{fig:north}).

\begin{table}[!htb]
\centering
\caption{Ablation of \sparc{} (S5, $3\times$; 30 Paired Runs)}
\label{tab:ablation}
\setlength{\tabcolsep}{3pt}
\begin{tabular}{@{}lccc@{}}
\toprule
Configuration & Delivered & C2 & Recovery$^\dagger$\\
\midrule
\sparc{} & \textbf{99.7\%} & \textbf{100\%} & $<0.1$ min\\
\quad without route-stability term & 99.3\% & 100\% & $<0.1$ min\\
\quad without gateway diversity & 62.3\% & 99.99\% & 7.6 min\\
\quad \ \ and without priority (MMF-TE) & 62.3\% & 63.0\% & 8.0 min\\
\quad on TinyLEO's ISL plan & 97.5\% & 99.3\%$^\ddagger$ & 0.2 min$^\ddagger$\\
Relaxed reference $\bar U$ & 100\% & 100\% & ---\\
\bottomrule
\multicolumn{4}{l}{\footnotesize $^\dagger$Mean over S2--S7 at $3\times$. $^\ddagger$Without the stability term.}
\end{tabular}
\end{table}

\begin{table}[!htb]
\centering
\caption{Service Quality at $3\times$ Load (Mean over S1--S7)}
\label{tab:side}
\setlength{\tabcolsep}{3.2pt}
\begin{tabular}{@{}lcccc@{}}
\toprule
Metric & TinyLEO & WP-TE & MMF-TE & \sparc\\
\midrule
C2 delivered & 4.2\% & 45.7\% & 69.5\% & \textbf{100\%}\\
Minutes with all 12 C2 routes up & 0\% & 0\% & 6\% & \textbf{100\%}\\
Priority inversions per run & 0 & 0 & 2836 & \textbf{0}\\
Recovery, S2--S7 (min) & 4.2$^\ast$ & 15.0 & 8.0 & $\bm{<0.1}$\\
One-way delay, delivered (ms) & 26.4 & 41.8 & 44.2 & 28.3\\
Jain index, best effort & 0.25 & 0.50 & 0.99 & 0.99\\
\bottomrule
\multicolumn{5}{l}{\footnotesize $^\ast$For a service that delivers 3--4\% of the traffic.}
\end{tabular}
\end{table}

\Cref{tab:side} confirms the guarantees. \sparc{} delivers C2 in full in every scenario, as \cref{thm:lex}(iv) predicts when C2 is feasible on its own. MMF-TE treats all classes alike and incurs thousands of priority inversions per run, and WP-TE loses C2 to its fixed gateways and weighted split. WP-TE requires 15.0 minutes on average to recover, and 51 minutes when a gateway is lost, because its demands wait for their gateway to return; MMF-TE requires 8.0 minutes because its candidates remain concentrated on the congested northern gateway; \sparc{} shows no measurable drop under the recovery metric. Among the methods that deliver the traffic, \sparc{} also achieves the lowest delay. The stability term changes C2 delivery, delay and recovery negligibly.

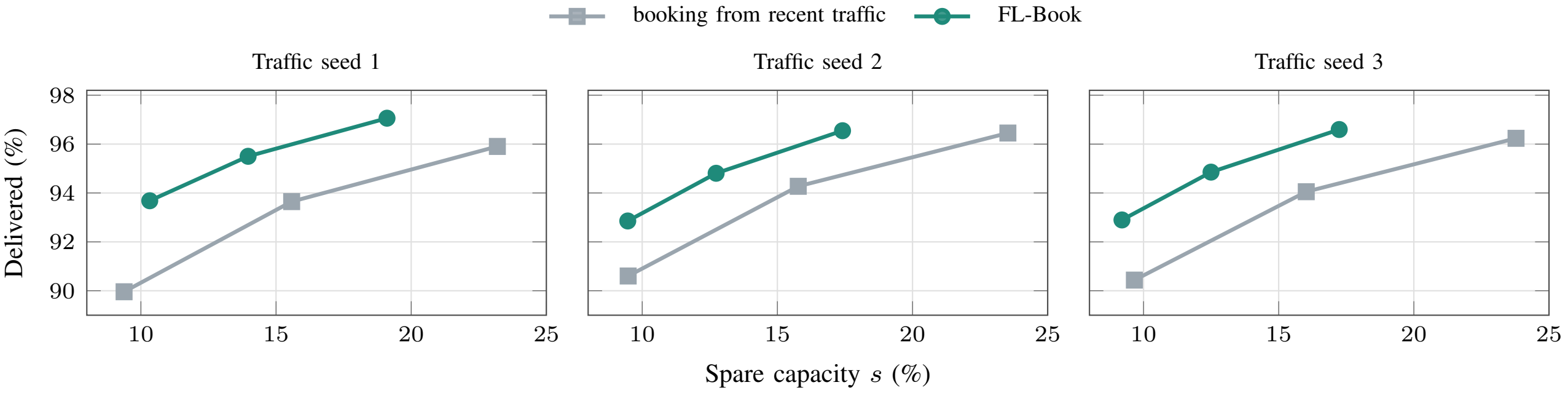
\begin{figure*}[!t]
\centering
\begin{tikzpicture}
\begin{groupplot}[group style={group size=3 by 1, horizontal sep=0.45cm, y descriptions at=edge left},
  width=0.36\textwidth, height=4.0cm, xmin=8, xmax=25, ymin=89, ymax=98.2, ymajorgrids, xmajorgrids, xtick={10,15,20,25}]
\nextgroupplot[ylabel={Delivered (\%)}, title={Traffic seed 1}, title style={font=\scriptsize, yshift=-3pt},
  legend to name=frleg, legend columns=2, legend style={column sep=6pt}]
\addplot[cGrey, very thick, mark=square*] table[x=s,y=d] {data/fr_base_1.dat};
\addplot[cTeal, very thick, mark=*] table[x=s,y=d] {data/fr_fl_1.dat};
\legend{booking from recent traffic, FL-Book}
\nextgroupplot[title={Traffic seed 2}, title style={font=\scriptsize, yshift=-3pt}, xlabel={Spare capacity $s$ (\%)}]
\addplot[cGrey, very thick, mark=square*] table[x=s,y=d] {data/fr_base_2.dat};
\addplot[cTeal, very thick, mark=*] table[x=s,y=d] {data/fr_fl_2.dat};
\nextgroupplot[title={Traffic seed 3}, title style={font=\scriptsize, yshift=-3pt}]
\addplot[cGrey, very thick, mark=square*] table[x=s,y=d] {data/fr_base_3.dat};
\addplot[cTeal, very thick, mark=*] table[x=s,y=d] {data/fr_fl_3.dat};
\end{groupplot}
\node[anchor=south] at ($(group c2r1.north)+(0,0.42)$) {\pgfplotslegendfromname{frleg}};
\end{tikzpicture}
\caption{Delivered--unused frontiers in the closed loop (S1, $3\times$, 30 two-hour windows per point) for booking from the last ten minutes ($\gamma=1.0,1.1,1.2$) and FL-Book ($\tau=0.6,0.7,0.8$), on three independent traffic seeds; triangles: notice-aware local training at $\tau=0.7$. Unused allocation is normalized by actual demand.}
\label{fig:frontier}
\end{figure*}

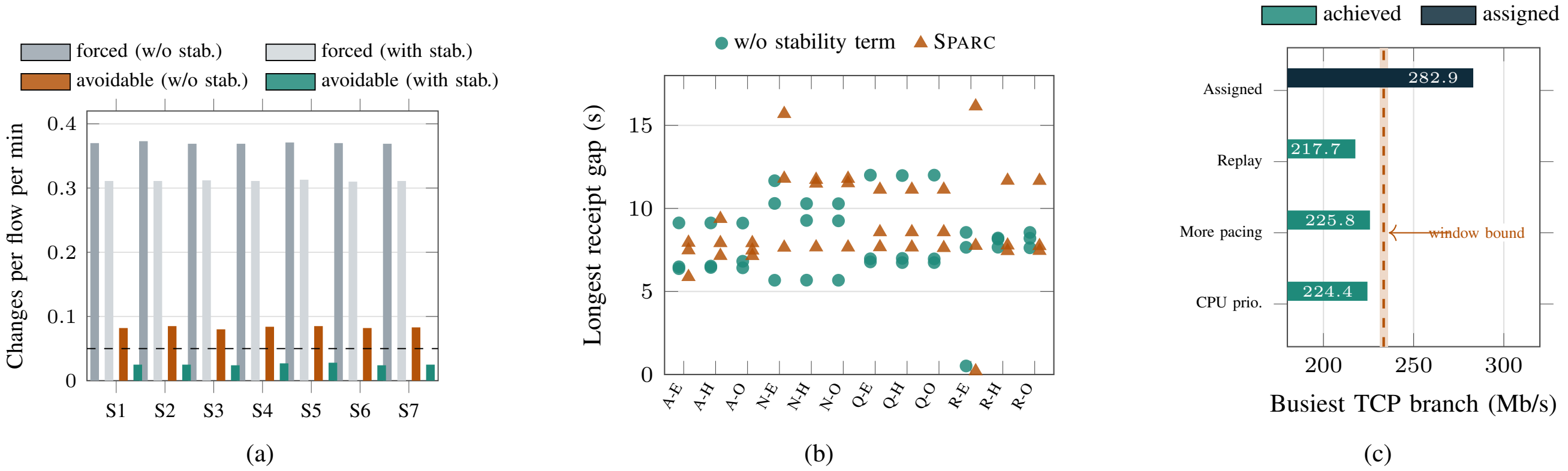
\begin{figure*}[!t]
\centering
\begin{minipage}[b]{0.32\textwidth}\centering\adjustbox{max width=\linewidth}{\begin{tikzpicture}
\begin{axis}[panel, paperbar, bar width=3pt, ymin=0, ymax=0.42,
  ylabel={Changes per flow per min}, xtick={1,...,7}, xticklabels={S1,S2,S3,S4,S5,S6,S7}, xmin=0.4, xmax=7.6, enlarge x limits=false,
  legend columns=2]
\addplot[fill=cGrey, draw=none] table[x=s, y=forced] {data/rc_v21.dat};
\addplot[fill=cGrey!45, draw=none] table[x=s, y=forced] {data/rc_sticky.dat};
\addplot[fill=cAmber, draw=none] table[x=s, y=avoid] {data/rc_v21.dat};
\addplot[fill=cTeal, draw=none] table[x=s, y=avoid] {data/rc_sticky.dat};
\addplot[black, dashed, sharp plot, forget plot, update limits=false] coordinates {(0.4,0.05)(7.6,0.05)};
\legend{forced (w/o stab.), forced (with stab.), avoidable (w/o stab.), avoidable (with stab.)}
\end{axis}
\end{tikzpicture}}\\[-1pt]{\footnotesize (a)}\end{minipage}\hfill
\begin{minipage}[b]{0.32\textwidth}\centering\adjustbox{max width=\linewidth}{\begin{tikzpicture}
\begin{axis}[panel, ymin=0, ymax=18, xmin=0.4, xmax=12.6,
  ylabel={Longest receipt gap (s)}, xtick={1,...,12},
  xticklabels={A-E,A-H,A-O,N-E,N-H,N-O,Q-E,Q-H,Q-O,R-E,R-H,R-O},
  xticklabel style={rotate=60, anchor=east, font=\tiny}, ymajorgrids, legend columns=2]
\addplot[only marks, mark=*, mark size=1.8pt, cTeal, opacity=0.85] table[x expr=\thisrow{li}-0.15, y=gap] {data/gap_v21.dat};
\addplot[only marks, mark=triangle*, mark size=2.2pt, cAmber, opacity=0.85] table[x expr=\thisrow{li}+0.15, y=gap] {data/gap_sticky.dat};
\legend{w/o stability term, \textsc{Sparc}}
\end{axis}
\end{tikzpicture}}\\[-1pt]{\footnotesize (b)}\end{minipage}\hfill
\begin{minipage}[b]{0.32\textwidth}\centering\adjustbox{max width=\linewidth}{\begin{tikzpicture}
\begin{axis}[panel, width=0.48\linewidth, xbar, bar width=6pt, xmin=180, xmax=320, clip=true, ymin=0.4, ymax=4.6,
  xlabel={Busiest TCP branch (Mb/s)}, ytick={1,2,3,4}, yticklabels={CPU prio.,More pacing,Replay,Assigned}, yticklabel style={font=\tiny}, xmajorgrids,
  nodes near coords, nodes near coords style={font=\tiny, anchor=east, text=white, xshift=-1pt},
  every node near coord/.append style={/pgf/number format/.cd,fixed,precision=1},
  legend columns=2]
\addlegendimage{area legend, fill=cTeal, draw=none}\addlegendentry{achieved}
\addlegendimage{area legend, fill=cNavy, draw=none}\addlegendentry{assigned}
\fill[cAmber!22] (axis cs:231.2,0.4) rectangle (axis cs:235.7,4.6);
\draw[cAmber, thick, dashed] (axis cs:233.4,0.4) -- (axis cs:233.4,4.6);
\addplot[fill=cTeal, draw=none, forget plot] coordinates {(224.4,1) (225.8,2) (217.7,3)};
\addplot[fill=cNavy, draw=none, forget plot] coordinates {(282.9,4)};
\node[font=\tiny, text=cAmber, fill=white, inner sep=1pt, anchor=center] at (axis cs:285,2.0) {window bound};
\draw[->, cAmber, thin] (axis cs:270,2.0) -- (axis cs:236.2,2.0);
\end{axis}
\end{tikzpicture}}\\[-1pt]{\footnotesize (c)}\end{minipage}
\caption{(a) Forced and avoidable route changes per flow per minute at $3\times$. Dashed: target of 0.05 avoidable changes. (b) Longest receipt gap per C2 link over three matched packet runs (S1, $3\times$, 17 snapshots). Sites: A Alert, N Inuvik, Q Iqaluit, R Resolute; destinations: E Esquimalt, H Halifax, O Ottawa. (c) Seed 3: rate assigned to the busiest TCP branch, rates achieved in fixed-window replays, and the window bound \eqref{eq:tcp} (shaded).}
\label{fig:rc}\label{fig:gaps}\label{fig:tcp}
\end{figure*}

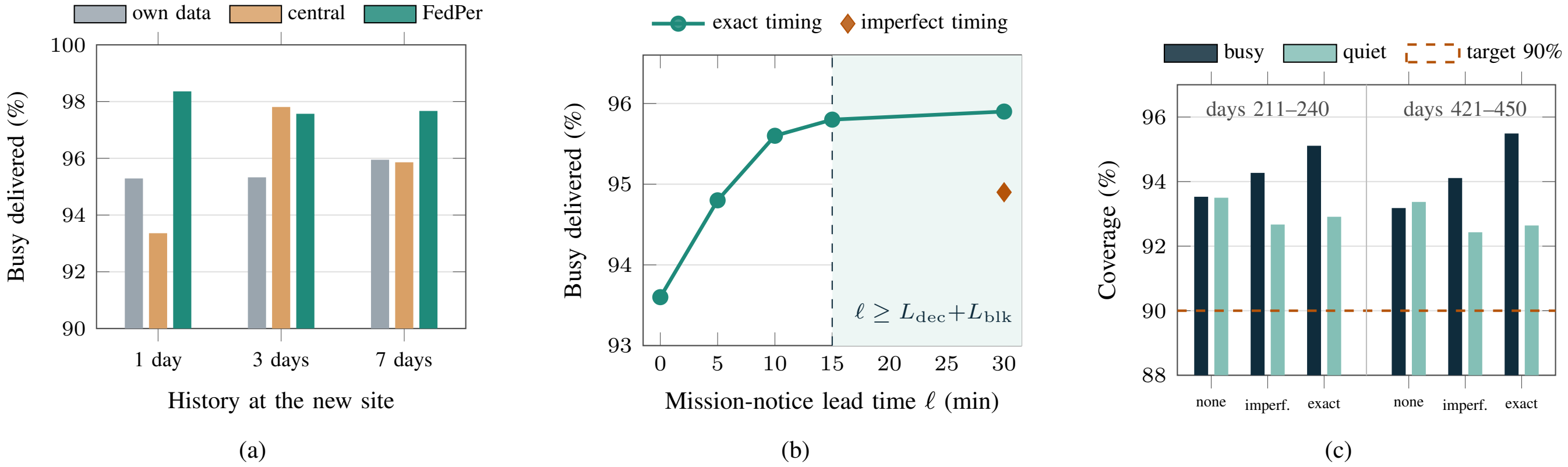
\begin{figure*}[!t]
\centering
\begin{minipage}[b]{0.32\textwidth}\centering\adjustbox{max width=\linewidth}{\begin{tikzpicture}
\begin{axis}[panel, paperbar, bar width=6pt, ymin=90, ymax=100,
  ylabel={Busy delivered (\%)}, symbolic x coords={1 day,3 days,7 days}, xtick=data, enlarge x limits=0.25,
  xlabel={History at the new site}, legend columns=3]
\addplot[fill=cGrey, draw=none] coordinates {(1 day,95.29)(3 days,95.33)(7 days,95.95)};
\addplot[fill=cSand, draw=none] coordinates {(1 day,93.36)(3 days,97.81)(7 days,95.86)};
\addplot[fill=cTeal, draw=none] coordinates {(1 day,98.36)(3 days,97.57)(7 days,97.67)};
\legend{own data, central, FedPer}
\end{axis}
\end{tikzpicture}}\\[-1pt]{\footnotesize (a)}\end{minipage}\hfill
\begin{minipage}[b]{0.32\textwidth}\centering\adjustbox{max width=\linewidth}{\begin{tikzpicture}
\begin{axis}[panel, xmin=-1.5, xmax=31.5, ymin=93, ymax=96.6,
  xlabel={Mission-notice lead time $\ell$ (min)}, ylabel={Busy delivered (\%)}, ymajorgrids, xtick={0,5,10,15,20,25,30},
  legend columns=2]
\fill[cTeal!8] (axis cs:15,93) rectangle (axis cs:31.5,96.6);
\draw[cNavy, dashed] (axis cs:15,93) -- (axis cs:15,96.6);
\node[font=\scriptsize, text=cNavy, anchor=south west] at (axis cs:16,93.15) {$\ell\ge L_{\rm dec}{+}L_{\rm blk}$};
\addplot[cTeal, very thick, mark=*] coordinates {(0,93.6)(5,94.8)(10,95.6)(15,95.8)(30,95.9)};
\addplot[only marks, mark=diamond*, mark size=3pt, cAmber] coordinates {(30,94.9)};
\legend{exact timing, imperfect timing}
\end{axis}
\end{tikzpicture}}\\[-1pt]{\footnotesize (b)}\end{minipage}\hfill
\begin{minipage}[b]{0.32\textwidth}\centering\adjustbox{max width=\linewidth}{\begin{tikzpicture}
\begin{axis}[panel, paperbar, bar width=4.5pt, ymin=88, ymax=97,
  ylabel={Coverage (\%)}, xtick={1,2,3,4.5,5.5,6.5}, xmin=0.4, xmax=7.1, enlarge x limits=false,
  xticklabels={none,imperf.,exact,none,imperf.,exact}, xticklabel style={font=\tiny},
  legend columns=3]
\addplot[fill=cNavy, draw=none] coordinates {(1,93.53)(2,94.27)(3,95.11)(4.5,93.18)(5.5,94.11)(6.5,95.49)};
\addplot[fill=cTeal!55, draw=none] coordinates {(1,93.50)(2,92.67)(3,92.91)(4.5,93.37)(5.5,92.43)(6.5,92.64)};
\addplot[cAmber, thick, dashed, sharp plot, update limits=false] coordinates {(0.4,90)(7.1,90)};
\legend{busy, quiet, target 90\%}
\node[font=\scriptsize, text=black!70] at (axis cs:2,96.2) {days 211--240};
\node[font=\scriptsize, text=black!70] at (axis cs:5.5,96.2) {days 421--450};
\draw[black!25] (axis cs:3.75,88) -- (axis cs:3.75,97);
\end{axis}
\end{tikzpicture}}\\[-1pt]{\footnotesize (c)}\end{minipage}
\caption{(a) A newly connected site at equal unused allocation at that site: busy traffic delivered (three traffic seeds). (b) Busy traffic delivered against notice lead time (20\% unused allocation, three seeds). Shaded: $\ell\ge L_{\rm dec}+L_{\rm blk}$ (\cref{cor:notice}). (c) Busy- and quiet-minute coverage of the frozen site guard on two held-out periods, without notice and with imperfect or exact 30-minute notice (site averages; five traffic seeds $\times$ three model seeds).}
\label{fig:newsite}\label{fig:notice}\label{fig:cov}
\end{figure*}

\subsection{Route Stability and Packet-Level Validation}

\begin{table}[!htb]
\centering
\caption{Packet-Level Validation in the Emulator}
\label{tab:pktval}
\small
\setlength{\tabcolsep}{2.5pt}
\begin{tabular}{@{}>{\raggedright\arraybackslash}p{0.52\columnwidth}l@{}}
\toprule
Measure & Result\\
\midrule
C2 reachability (4 sites, 180 snapshots) & 720 / 720\\
Traffic sent, $1\times$, 120 snapshots & 99.39\%\\
C2 loss inside tagged windows, $1\times$ & 10 of 14.7 million packets\\
C2 loss over the entire run, $1\times$ & 2.76\% (727{,}191 / 26.3M)\\
Alert access-change gap, staged vs.\ unstaged & 0.34\,s vs.\ 10.2\,s\\
Longest gap, fallback cases & 14.5\,s\\
Budgeted flows within delay limit, $3\times$ (S1 / S5) & 94.9\% / 95.8\%\\
C2 one-way delay per link, $3\times$ & 47--69\,ms\\
Accepted traffic, simulator vs.\ emulator & 99.1\% / 99.1\%\\
\bottomrule
\end{tabular}
\end{table}

\Cref{tab:pktval} summarizes reachability, loss denominators and delay checks independent of the stability ablation. \Cref{fig:rc}(a) separates route changes by cause over the 210 runs at $3\times$ (seven scenarios, 30 seeds). Without the stability term, 82\% of changes are forced (0.370 of 0.453 per flow per minute), as expected from satellite motion. The stability term reduces avoidable changes, caused by re-planning or re-splitting while the previous path remains valid, from 0.083 to 0.026 ($-69\%$) and all changes by 26\%, and raises delivered traffic at $3\times$ by 0.2--0.3 points, as \cref{lem:churn} anticipates. A change of the main path is a reallocation, not by itself a packet outage. \sparc{} keeps avoidable changes below 0.05 per flow per minute (one change by choice every 20 minutes) in 97\% of runs.

In a 120-snapshot run at $1\times$ the applications sent 99.39\% of the offered traffic. The loss denominator matters: 10 of 14{,}737{,}674 C2 packets were lost inside the tagged windows, but 727{,}191 of 26{,}301{,}087 over the continuous run, with no capture drops; the losses outside the windows coincide with reconfiguration and access changes, although their causes were not isolated. The staged change reduced one gap at Alert from 10.2 to 0.34\,s, whereas changes that coincided with an ISL or feeder change still reached 14.5\,s. In full S1 and S5 runs at $3\times$, 94.9\% and 95.8\% of the budgeted flow records met their delay limits, and C2 one-way delays were 47--69\,ms per pair. Simulator and emulator both admitted 99.1\% in S5, yet selected different gateway splits; equal admission does not imply identical paths.

\begin{table}[!htb]
\centering
\caption{Route-Stability Term on Real Packets (S1, $3\times$, 17 Snapshots; Each Pair Is Without / With)}
\label{tab:pkt}
\setlength{\tabcolsep}{2.4pt}
\begin{tabular}{@{}lcccc@{}}
\toprule
Seed & Sent (\%) & C2 loss (\%) & Longest gap (s) & Route changes\\
\midrule
1 & 87.7 / 88.7 & 1.74 / 1.45 & 12.0 / 15.7 & 0.408 / 0.327\\
2 & 93.9 / 92.7 & 2.63 / 2.03 & 7.7 / 7.8 & 0.378 / 0.376\\
3 & 95.7 / 86.2 & 2.15 / 2.12 & 11.7 / 16.2 & 0.386 / 0.307\\
Mean & 92.4 / 89.2 & 2.17 / 1.87 & 10.4 / 13.2 & 0.391 / 0.337\\
\bottomrule
\end{tabular}
\end{table}

\Cref{tab:pkt} and \cref{fig:gaps}(b) compare three matched packet runs with and without the stability term; within each seed the runs differ only in this term. The term reduces route changes per eligible flow-minute by 13.8\% and C2 loss in every seed, but the longest gap is longer in every seed and the traffic sent is lower in two of three: in this small single-scenario sample, fewer simulated route changes do not translate into shorter packet interruptions. For the largest drop (seed 3), a fixed-topology replay exposes a transport limit on one branch. For a connection with congestion window $W$ segments, payload MSS in bytes and round-trip time RTT in seconds, the sustained window-limited rate over intervals long compared with the RTT is about
\begin{equation}
R_{\rm TCP}\approx 8\,W\cdot{\rm MSS}/{\rm RTT}\ \ \text{bit/s}
\label{eq:tcp}
\end{equation}
\cite{mathis1997tcp}; the window bounds outstanding data, not the instantaneous rate, so \eqref{eq:tcp} is a steady-state diagnostic. For the busiest branch, the measured $W=3819$ segments of 1188 bytes and an RTT of 154--157\,ms give 231--236\,Mb/s, whereas the split assigned 282.9\,Mb/s (\cref{fig:tcp}(c)); more pacing credit or CPU priority raised the achieved 217.7\,Mb/s only to 225.8 and 224.4\,Mb/s. This constrains one branch and does not fully explain the seed-3 deficit; a per-path ceiling \eqref{eq:tcp} in $\cF_q$ is a candidate remedy yet to be validated.

\subsection{Federated Booking and Coverage}

\Cref{fig:frontier} shows the closed-loop frontiers: on every seed FL-Book's measured frontier lies above the baseline's. This is an empirical finding: \cref{thm:frontier} concerns population optima of an uncongested model, whereas \eqref{eq:metric} averages window ratios of controller allocations. \Cref{tab:flseed} reports the equal-cost gain \eqref{eq:gain}: $+2.8$, $+2.1$ and $+2.5$ points of all traffic (seven supported seed--level points, range 1.8--3.2) and $+4.0$, $+3.6$ and $+3.2$ points of busy traffic weighted by volume. At about 19\% unused allocation the share of traffic left unserved falls from 5.3\% to 2.9\%. The recent-traffic rule, however, receives no notices. Against the equally informed local model, interpolated at its own cost (12.6\%, 13.4\% and 13.3\%), the federated frontier delivers 0.40, 0.61 and 0.29 points \emph{less}: with equal histories, the gain stems from notice-aware quantile booking rather than from parameter sharing. The gain is the same at $1\times$ and in S5, where the booking, not the network, limits delivery. The per-window busy average is unreliable: on seed 2 one window with a single busy site-minute (0.14\% of busy demand) lowers it by about 0.8 points.

\begin{table}[!htb]
\centering
\caption{FL-Book Gain at Equal Unused Allocation (Points). Columns 2--4: vs.\ the Recent-Traffic Rule, Mean (Range) over Levels in Its Cost Range; Column 5: vs.\ Notice-Aware Local Training at Its Own Cost}
\label{tab:flseed}
\setlength{\tabcolsep}{3pt}
\setlength{\tabcolsep}{2.5pt}
\begin{tabular}{@{}lcccc@{}}
\toprule
Seed & All traffic & Busy, volume & Busy, window & Local\\
\midrule
1 & $+2.8$ (2.4--3.2) & $+4.0$ (3.3--4.7) & $+5.4$ & $-0.40$\\
2 & $+2.1$ (1.8--2.3) & $+3.6$ (3.0--4.2) & $+0.5$ & $-0.61$\\
3 & $+2.5$ (2.2--2.8) & $+3.2$ (2.7--3.8) & $+3.9$ & $-0.29$\\
\bottomrule
\end{tabular}
\end{table}

Federation helps a site with little history (\cref{fig:newsite}(a)). With 1, 3 or 7 days of history at one site, 14 at the others, and equal unused allocation at that site (20\% of its demand), FedPer delivers 98.4\% of the site's busy traffic with one day of history, against 95.3\% for local training and 93.4\% for central pooling, and it outperforms local training in all nine history--seed pairs (one model initialization); with three days, central pooling is slightly ahead (97.8\% versus 97.6\%). The other sites then receive less unused allocation (12.4\% versus 17.2\%) and deliver 92.9\% versus 94.4\% of their busy traffic; this is not network-wide dominance.

With 20\% unused allocation, the busy traffic delivered rises from 93.6\% without notice to 94.8\%, 95.6\%, 95.8\% and 95.9\% with 5, 10, 15 and 30 minutes of lead (\cref{fig:notice}(b)). The measured curve is monotone and flattens beyond $L_{\rm dec}+L_{\rm blk}=15$ minutes, consistent with \cref{cor:notice}, which concerns optimal rules rather than a fitted model. An imperfectly timed 30-minute notice gives 94.9\%, between no notice and exact timing.

For the site-total upper forecast, one global correction covered 90\% of busy but only 53--59\% of quiet minutes. The site guard, tuned on days 181--210 and frozen, was tested on days 211--240 and 421--450 (\cref{fig:cov}(c)); a check (traffic seed, model seed, notice setting, site, regime) passes if at least 90\% of its targets lie at or below the upper forecast. On days 211--240, 358 of 360 checks passed (the misses, at one site with exact notice, reached 89.42\% and 89.95\%), and on days 421--450 all 360 (lowest 90.28\%), with an upper-forecast margin of 24.8\%, 16.8\% and 14.0\% of demand without, with imperfect and with exact notice. These dependent checks describe held-out coverage, not a guarantee.

\section{Conclusion}
\label{sec:conclusion}
Sparse LEO constellations can carry multi-class mission traffic under one closed loop with verifiable components. Source-to-destination reachability is necessary, and a certified connected topology is a sufficient design policy that provides it; on the same candidate paths, the lexicographic split changes \emph{who} is served, while gateway diversity, in agreement with the subset cut condition and the feeder theorem, changes \emph{how much}; and the stability term removes most avoidable route changes, although on packets it trades them for longer worst-case receipt gaps. Notice-aware quantile booking adds 1.8--3.2 points at equal unused allocation, and federation helps most for a site with little history. On the high-latitude case study \sparc{} delivers a mean per-minute fraction near 100\% at three times the planned traffic, against 3\%, 31\% and 62\% for TinyLEO, weighted-priority and max-min fair traffic engineering.

The results rest on planning assumptions, a cell aggregation and synthetic orbits and booking data. The topology comparison is not made at equal optical power, the weighted and max-min baselines were not rerun on the gateway-diverse candidate lists, the matched packet comparison covers one scenario and three seeds on a single virtual machine, optical acquisition transients are not modeled, the gateway-diversity gain is not separated from the re-split change, the cold-start comparison uses one model initialization, and no experiment combines booking, routing and transport end to end.

\IEEEtriggeratref{11}
\bibliographystyle{IEEEtran}
\bibliography{refs}

\end{document}